%% file: main.tex
\documentclass[11pt,a4paper,twoside]{article}

\usepackage[T1]{fontenc}
\usepackage{microtype}
\usepackage[round,authoryear]{natbib}
\usepackage{geometry}
\input{macros}

\title{\textbf{Clustering in a Bi-metric Framework}}

\author{
\begin{minipage}[t]{0.32\textwidth}
    \centering
    Pinki Pradhan\textsuperscript{$*,\dagger$}\\
    \small\href{mailto:pinki.pradhan@niser.ac.in}{\texttt{pinki.pradhan@niser.ac.in}}
\end{minipage}%
\hfill
\begin{minipage}[t]{0.32\textwidth}
    \centering
    Anup Bhattacharya\textsuperscript{$*,\dagger$}\\
    \small\href{mailto:anup@niser.ac.in}{\texttt{anup@niser.ac.in}}
\end{minipage}%
\hfill
\begin{minipage}[t]{0.32\textwidth}
    \centering
    Ragesh Jaiswal\textsuperscript{$\ddagger$}\\
    \small\href{mailto:rjaiswal@cse.iitd.ac.in}{\texttt{rjaiswal@cse.iitd.ac.in}}
\end{minipage}
}
\date{}

\begin{document}
\maketitle

\begingroup
\renewcommand{\thefootnote}{\fnsymbol{footnote}}
\footnotetext[1]{National Institute of Science Education and Research, Bhubaneswar 752050, India.}
\footnotetext[2]{Homi Bhabha National Institute, Training School Complex, Anushakti Nagar, Mumbai 400094, India.}
\footnotetext[3]{Department of Computer Science and Engineering, IIT Delhi, India.}
\endgroup
\setcounter{footnote}{0} 

\raggedbottom
\allowdisplaybreaks[1]

\begin{abstract}
     We study $k$-clustering problems given access to two distance oracles, a \emph{weak oracle} and a \emph{strong oracle}. Querying the weak oracle is cheap, but its distance estimates are noisy. In contrast, the strong oracle returns exact distances but is expensive to query. Clustering problems have previously been studied with access to two distance oracles, typically under the assumption that weak oracle answers are independently noisy with some probability less than half. In this work, we remove this independence assumption. The only assumption we impose on the weak oracle is that it gives a $c$-approximate answer, for some $c\geq 1$. To our knowledge, we provide the first algorithms for $k$-clustering in this model. For the $k$-means problem in general metric spaces, we design a $(O(c^2),O(1))$-bi-criteria approximation algorithm using $O(c^2 nk)$ weak oracle queries. For the $k$-center problem, we argue that Gonzalez's algorithm gives a $2c$-approximation using $O(nk)$ weak oracle queries. However, we prove that any algorithm that gives a better than $c$-approximation for $k$-center in general metric spaces requires $\Omega(n)$ strong oracle queries. We design constant factor approximation algorithms for $k$-means and $k$-centers problems in metric spaces with bounded doubling dimension, and also in metric spaces with bounded doubling dimension and bounded aspect ratio. These algorithms use only a small number of strong oracle queries, which is the critical resource in these models. We note that the constant factors achieved by the above algorithms are independent of $c$. A key subroutine of our clustering algorithms on metric spaces with bounded doubling dimension and bounded aspect ratio is an algorithm for the approximate distance estimation that gives an almost exact distance estimate for any pair of input points. For approximate distance estimation, we develop two algorithms: one based on a well-separated pair decomposition (WSPD) and the other on a shortcut-reachable graph construction. We implement our bi-criteria approximation algorithms for $k$-means and also for $k$-clustering algorithms using WSPD and shortcut-reachable graphs on synthetic and real-world datasets. We evaluate the performance of these algorithms and show that they perform well in practice.
\end{abstract}

\input{intro}

\input{related-work-main}
\input{prelims-main}
\input{wkm++}
\input{wspd}
\input{exp-main}
\section*{Acknowledgements}

 Anup Bhattacharya acknowledges the support from the SERB, CRG grant (CRG/2023/002119).
\bibliographystyle{apalike}
\bibliography{ref}

\appendix
\input{appen-prelims}
\input{appen-related-work}

\input{appen-clustering-ddim}

\input{appen-wspd}
\input{sr}
\input{km-lower}
\input{relation-to-adv}

\input{appen-exp}

\end{document}

%% file: macros.tex
\usepackage[table, dvipsnames]{xcolor}
\usepackage{array, makecell, multirow, booktabs}
\usepackage{amsmath, amssymb, amsthm}
\usepackage{graphicx}
\usepackage{adjustbox}
\usepackage{fancyvrb}
\usepackage{comment, float}
\usepackage[ruled]{algorithm2e}
\usepackage{hyperref} 

\newcommand{\eps}{\epsilon}

\newcommand{\EE}{\mathbb{E}}

\newtheorem{thm}{Theorem}[section]
\newtheorem{lem}{Lemma}[section]

\newtheorem{remark}{Remark}[section]
\newtheorem{claim}{Claim}[section]

\newtheorem{defn}{Definition}[section]

\newcommand{\Tds}{\widetilde{D}^2}


%% file: intro.tex
\section{Introduction} 

Clustering data items into groups is a very common task in practice. Typically, data items are represented as points in a metric space, where the distances between any two points represent the similarity or dissimilarity of the two items. Common algorithms for clustering such as the Lloyd's heuristic for $k$-means problem or the Gonzalez's algorithm for $k$-center clustering \citep{G1986} assume distances between all pairs of points are provided as input. However, in practice, it might not be realistic to assume that all pairwise distances are known. Several recent works, aimed at closing this gap, design algorithms for clustering problems with limited distance information \citep{BDJW2024, DGLR2025, REGS2026, BGT2024, BDJNWZZ2025, PBJ2026, SANMRK2023, ARSS2026, FJV2026}. Typically, these problems are modeled as having access to distance oracles of varied accuracy. It is easy to show lower bounds when we do not have any reliable distance estimates for some pairs of input points. Hence, these works typically assume access to an {\em exact distance oracle} which might be very expensive to query but always returns the exact distance between the two points, and also access to a {\em noisy distance oracle} that is much cheaper to query but only gives noisy estimates of the distances. In the era of LLMs, these kinds of models have become very popular to analyze algorithms for clustering and related tasks, where the exact oracle might be modeled using a large and expensive model, and the noisy oracle with a much cheaper embedding. Several recent works designed algorithms for clustering problems in the above model \citep{BDJW2024, DGLR2025,REGS2026,BGT2024,BDJNWZZ2025,PBJ2026,SANMRK2023}.

A common modeling assumption of the above works is that the noisy oracle answers are {\em persistent\footnote{Noisy oracle gives the same answer even if it is asked the same query multiple times.}}, but on any input, the noisy oracle might err independently with some probability less than $1/2$ \citep{BDJW2024,DGLR2025,REGS2026,PBJ2026,ARSS2026, FJV2026}. This independence assumption often makes the design of algorithms and their analysis substantially easier. In this work, we study clustering problems with access to two distance oracles. Let $X\subset \mathcal{X}$ be a set of $n$ points in a metric space $(\mathcal{X},D)$. We assume that neither the coordinates of the points nor distances between any pairs of points are provided as part of the input. Instead, any distance information can be accessed only by querying an oracle. We consider a bi-metric framework that models scenarios where rough distance estimates can be accessed at a low cost, but accurate distance estimates are expensive. More specifically, we assume the following kinds of distance oracles in our bi-metric framework.

\begin{itemize}
    \item \textbf{Strong oracle}: For any $(x,y)\in X\times X$, it returns the exact distance $D(x,y)$ between $x$ and $y$. We assume the cost of a query to this oracle is large.\footnote{Our results hold within a constant factor if the strong oracle responses are within a constant factor of the exact distances.}
    \item \textbf{Weak oracle}: For any $(x,y)\in X\times X$, it returns $d(x,y)$ such that $D(x,y) \leq d(x,y) \leq c \cdot D(x,y)$, where $c\geq 1$. The cost of a query to the weak oracle is assumed to be small.
\end{itemize} 

The distance estimates from these oracles are assumed to satisfy the metric property. Next, we define the $k$-means and $k$-center clustering problems. 

\begin{defn}($k$-means problem) Given a set $X$ of $n$ points in a metric space $(\mathcal{X},D)$ and an integer $k$, the objective of the $k$-means problem is to return a set $C\subset \mathcal{X}$ of $k$ centers such that the cost function $\sum_{x\in X} D^2(x,C)$ is minimized. \end{defn}

\begin{defn}($k$-center problem) Given a set $X$ of $n$ points in a metric space $(\mathcal{X},D)$ and an integer $k$, the objective of the $k$-center problem is to return a set $C\subset \mathcal{X}$ of $k$ centers such that the cost function $\max_{x\in X} D(x,C)$ is minimized. \end{defn}

One key subroutine of some of our algorithms for $k$-means and $k$-center problems is an algorithm for the {\em approximate distance estimation} problem that provides a close estimate of the distance between any pair of points in $X$. Computing the exact distance between any pair of input points requires a large number of strong oracle queries. 
On the other hand, relying only on the weak oracle gives a $c$-approximate distance, which might not be accurate enough. Our objective is to design a data structure that uses a small number of strong oracle queries and returns a $(1+\eps)$-approximation for the distance between any two points, for some $\eps>0$. We formalize this problem as follows.

\begin{defn}(Approximate Distance Estimation) Given a set $X \subset \mathcal{X}$ of points and access to distance oracles and $\eps>0$, the objective is to build a data structure that, for any pair $(x,y)$, returns an estimate $\Tilde{d}(x,y)$ such that $D(x,y) \leq \Tilde{d}(x,y) \leq (1+\eps) \cdot D(x,y)$. \end{defn}

\subsection{Our results} We state our main results for the clustering problems below and summarize them in Table \ref{tab:clustering-results1}. 

\paragraph{Results for general metric spaces} We design a $(O(c^2),O(1))$-bi-criteria approximation algorithm for $k$-means using $O(c^2 nk)$ weak oracle queries. We state the result below.

\begin{table*}[t]
\centering
\footnotesize
\setlength{\tabcolsep}{2.2pt}
\renewcommand{\arraystretch}{1.1}

\begin{tabular}{|l|l|c|c@{\hspace{12pt}}|c|c@{\hspace{12pt}}|c|c|}
\hline
\multirow{2}{*}{\textbf{Problem}} & \multirow{2}{*}{\textbf{Bound}}
& \multicolumn{2}{c|}{\textbf{General Metric}}
& \multicolumn{2}{c|}{\textbf{Bounded ddim.}}
& \multicolumn{2}{c|}{\textbf{Bounded ddim. and aspect ratio}} \\
\cline{3-8}
& & \textbf{AF} & \textbf{SO} & \textbf{AF} & \textbf{SO} & \textbf{AF} & \textbf{SO} \\
\hline

\multirow{4}{*}{$k$-means}
  & \multirow{2}{*}{Upper}
  & \makecell{$(O(c^2), O(1))$ \\ {\scriptsize (Thm.~\ref{thm:appen-weak-bicriteria})}}
  & $0$
  & $O(1)$
  & \makecell{$\tilde{O}(k^2 c^{O(1)})$ \\ {\scriptsize (Thm.~\ref{thm:dd-km-ub})}}
  & $O(1)$
  & \makecell{$\tilde{O}(k c^{O(1)} + k^2)$ \\ {\scriptsize (Thms.~\ref{thm:k-means-bddbar}, \ref{thm:k-means-sr})}} \\
\cline{2-8}
  & \multirow{2}{*}{Lower}
  & $< c$
  & \makecell{$\Omega(k^2)$ \\ {\scriptsize (Thm.~\ref{thm:general-km-lb})}}
  & - 
  & - 
  & - 
  & - \\ 

\hline

\multirow{4}{*}{$k$-center}
  & \multirow{2}{*}{Upper}
  & $2c$
  & \makecell{$0$ \\ {\scriptsize \citet{G1986}}}
  & $2+\eps$
  & \makecell{$\tilde{O}(k^2 c^{O(1)})$ \\ {\scriptsize (Thm.~\ref{thm:dd-kc-ub})}}
  & $2+\eps$
  & \makecell{$\tilde{O}(k c^{O(1)})$ \\ {\scriptsize (Thms.~\ref{thm:wspd-kc}, \ref{thm:alpha-sr-kc})}} \\
\cline{2-8}
  & \multirow{2}{*}{Lower}
  & $< c$
  & \makecell{$\Omega(n)$ \\ {\scriptsize (Thm.~\ref{thm:general-kc-lb})}}
  & - 
  & - 
  & - 
  & - \\ 
\hline
\end{tabular}
\caption{Summary of main results for clustering in general metric spaces, metric spaces with bounded doubling dimension, and doubling metric spaces with bounded aspect ratio, where AF, SO denote approximation factor, number of strong oracle queries, respectively. $\tilde{O}$ hides dependencies on $\log c$, $\log n$, $\eps$, the doubling dimension $ddim$, and the aspect ratio $\Delta$.}
\label{tab:clustering-results1}
\end{table*}

\begin{thm}(Thm.~\ref{thm:appen-weak-bicriteria} in Section \ref{sec:appen-wkm++})  \label{thm:weak-bicriteria} There exists an algorithm that gives a $(O(c^2),O(1))$-bi-criteria approximation\footnote{An ($\alpha,\beta)$-bi-criteria approximation for $k$-means returns a set of $\alpha k$ centers whose cost is at most $\beta$ times the cost of the optimal solution with respect to $k$ centers.} for $k$-means in general metric spaces using $O(c^2 nk)$ weak oracle queries and succeeds with probability at least $1-\exp(-\frac{1}{128c^2})$. \end{thm}

We observe that Gonzalez's algorithm gives a $2c$-approximation for the $k$-center problem in general metric spaces using $O(nk)$ weak oracle queries~\cite{G1986}. However, we show that unlike $k$-means, there does not exist any algorithm for $k$-center in general metric spaces that gives a better than $c$-approximation using only weak oracle queries. In particular, we show that achieving any better than $c$-approximation for $k$-center in general metric spaces requires $\Omega(n)$ strong oracle queries, even for the $2$-center problem. We state the result below.

\begin{thm}(Thm.~\ref{thm:general-kc-lb} in Section \ref{sec:k-center-lb-gen}) \label{thm:k-center-lb-main} Any algorithm that gives a better than $c$-approximation for the $2$-center problem in general metric spaces requires $\Omega(n)$ strong oracle queries. \end{thm}

For the $k$-means problem in general metric spaces, we show that one requires $\Omega(k^2)$ strong oracle queries to obtain any better than $c$-approximation.

\begin{thm}(Thm.~\ref{thm:general-km-lb} in Section \ref{sec:k-means-lb-gen}) \label{thm:general-km-lb-main} Let $c > k$. Any algorithm that achieves a better than $c$-approximation for $k$-means in general metric spaces in the bi-metric framework requires $\Omega(k^2)$ strong oracle queries. \end{thm}

\paragraph{Results for metric spaces with bounded doubling dimension and bounded aspect ratio:} Henceforth, we restrict our attention to designing algorithms for clustering problems on metric spaces with special properties. First, we assume that the strong oracle metric has doubling dimension $ddim$ and bounded aspect ratio $\Delta$. A metric space is said to have doubling dimension $ddim$ if a ball $B(x,2r)$ of radius $2r$ can be covered with at most $2^{ddim}$ balls $B(y,r)$ of radius $r$. It follows that a ball $B(x,2r)$ with respect to the weak oracle metric can be covered with at most $(2c)^{ddim}$ balls $B(y,r)$ of radius $r$. Hence, the doubling dimension of the weak oracle metric $ddim_W$ is at most $ddim \cdot \log 2c$. Since the strong oracle metric has aspect ratio $\Delta$, the aspect ratio of the weak oracle metric is $\Delta_W\leq c\Delta$. We design algorithms for $k$-means and $k$-center problems in (strong oracle) metric spaces with doubling dimension $ddim$ and aspect ratio $\Delta$. We develop two algorithmic approaches, one based on a well-separated pair decomposition (WSPD) and the other on shortcut-reachable graph data structures. Both approaches give the following guarantees for the $k$-means and $k$-center problems.

\begin{thm}(Thms.~\ref{thm:k-means-bddbar}, \ref{thm:k-means-sr}) \label{thm:bi-metric-km-wspd} Let $0<\eps \leq 1$. There exists a randomized algorithm that gives a constant factor approximation with constant probability for $k$-means in a metric space of doubling dimension $ddim$ and aspect ratio $\Delta$ using $O(k\cdot (2c)^{ddim_W}\cdot \eps^{-ddim_W}\cdot \log(\Delta_W)+k^2)$ strong oracle queries, where $ddim_W\leq ddim \cdot \log 2c$ and $\Delta_W\leq c\cdot \Delta$. \end{thm}

\begin{thm}(Thms.~\ref{thm:wspd-kc}, \ref{thm:alpha-sr-kc}) \label{thm:bi-metric-kc-wspd} Gonzalez's algorithm can be implemented to give a $(2+\eps)$-approximation for $k$-center on metric spaces with doubling dimension $ddim$ and aspect ratio $\Delta$ using $O(k \cdot(2c)^{ddim_W} \eps^{-ddim_W} \log(\Delta_W))$ strong oracle queries, where $ddim_W\leq ddim \cdot \log 2c$ and $\Delta_W\leq c\cdot \Delta$. \end{thm}

\paragraph{Results for approximate distance estimation} The algorithms above for clustering using WSPD and shortcut-reachable graph-based approaches in metric spaces with bounded doubling dimension and bounded aspect ratio use a subroutine for the {\em approximate distance estimation} problem. We develop two algorithmic approaches for {\em approximate distance estimation} in metric spaces with bounded doubling dimension and bounded aspect ratio. Next, we state our results for the approximate distance estimation problem. We start by showing a $\Omega(n)$ strong oracle query lower bound for approximate distance estimation in two dimensional Euclidean spaces.

\begin{thm}(Theorem \ref{thm:lb-dist-est} in Section \ref{sec:approx-dist}) There exists an instance in the two-dimensional Euclidean space with bounded aspect ratio such that any algorithm for the approximate distance estimation problem in the bi-metric framework requires $\Omega(n)$ strong oracle queries. \end{thm}

This lower bound establishes that $\Omega(n)$ strong oracle queries are necessary in the worst case, even for datasets with constant doubling dimension and bounded aspect ratio. Next, we describe two algorithms for approximate distance estimation in (strong oracle) metric spaces of doubling dimension $ddim$ and aspect ratio $\Delta$. The first uses a well-separated pair decomposition (WSPD), while the second uses a shortcut-reachable graph data structure. We state our results for approximate distance estimation using WSPD below.

\begin{thm}(Theorem \ref{thm:dist-est-wspd} in Section \ref{sec:wspd}) There exists an algorithm that given a set $X$ of $n$ points in a (strong oracle) metric space with doubling dimension $ddim$, builds a data structure for $(1+\eps)$-approximate distance estimation using $O((4c)^{ddim_W}\cdot \eps^{-ddim_W}\cdot n)$ strong oracle queries, where $ddim_W\leq ddim \cdot \log 2c$. \end{thm}

We adapt the shortcut-reachable graph data structure proposed by \citet{IX2023} for the approximate distance estimation problem and obtain the following result, the proof of which is given in Section \ref{sec:sr-dist}.

\begin{thm}(Theorem~\ref{claim:alpha-sr-dist} in Section \ref{sec:sr-dist}) There exists an algorithm that given a set $X$ of $n$ points in a (strong oracle) metric space with doubling dimension $ddim$ and aspect ratio $\Delta$, builds a data structure for $(1+\eps)$-approximate distance estimation using $O((2c)^{ddim_W} \cdot \eps^{-ddim_W} \cdot n \cdot \log(\Delta_W))$ strong oracle queries, where $ddim_W\leq ddim\cdot \log 2c$ and $\Delta_W\leq c\cdot \Delta$. \end{thm}

\paragraph{Results for metric spaces with bounded doubling dimension:} We also design algorithms for $k$-means and $k$-center clustering problems without the bounded aspect ratio assumption. We show the following results for $k$-means and $k$-center problems in (strong oracle) metric spaces of doubling dimension $ddim$. 

\begin{thm}(Theorem~\ref{thm:dd-km-ub} in Section \ref{sec:appen-km-ddim}) \label{thm:km-dd} There exists a randomized algorithm that returns an $O(1)$-approximation for $k$-means with constant probability in metric spaces with doubling dimension $ddim$ using $O((4c^2)^{2\cdot ddim_W}k^2\log^2 n)$ strong oracle queries, where $ddim_W\leq ddim\cdot \log 2c$. \end{thm}

\begin{thm}(Theorem~\ref{thm:dd-kc-ub} in Section \ref{sec:appen-kc-ddim}) \label{thm:kc-dd} Let $0<\eps \leq1$. There exists an algorithm that returns a $(2+\eps)$-approximation for $k$-center in metric spaces with doubling dimension $ddim$ using $O(k^2(8c^2/\eps)^{ddim_W})$ strong oracle queries, where $ddim_W\leq ddim\cdot \log 2c$. \end{thm}






\noindent\textbf{Our key contributions:} We initiate the study of $k$-clustering and approximate distance estimation problems in the bi-metric framework proposed by \citet{XSI2024}. Some of our main contributions are as follows.
\begin{itemize}
	\item Oversampling $k$-means++ of \citet{ADK2009} can be adapted in the bi-metric framework to give a constant factor bi-criteria approximation for $k$-means in general metric spaces using only weak oracle queries, where the constant factor is independent of $c$.
	\item On metric spaces with bounded doubling dimension and bounded aspect ratio, we give two algorithmic approaches for $(1+\eps)$-approximate distance estimation, and use these primitives to implement Oversampling $k$-means++ and Gonzalez's algorithm to solve $k$-means and $k$-center problems, respectively. 
	\item Oversampling $k$-means++ and Gonzalez's algorithm are commonly used to solve $k$-means and $k$-center problems in practice. Our work gives evidence to the robustness of these algorithms in the sense that these algorithms can be used to give good approximate solutions even in the presence of noisy data.
	\item We conduct detailed experiments to evaluate the performance of our algorithms for $k$-means and $k$-center problems. We implement algorithms based on WSPD and shortcut-reachable graphs on synthetic and real-world datasets, and show that these algorithms give good empirical guarantees while using a small percentage of strong oracle queries.
\end{itemize}

\noindent\textbf{Comparisons with known results:} To the best of our knowledge, clustering results obtained using the adversarial quadruplet oracle of \citet{GRS2024} seem to be the closest to our work. \citet{GRS2024} define a quadruplet oracle with adversarial noise as follows. Given a parameter $\mu\geq 0$ and two pairs of points $(v_1,v_2)$ and $(v_3,v_4)$, the oracle returns {\em Yes} if $D(v_1,v_2)<\frac{1}{1+\mu} D(v_3,v_4)$; returns {\em No} if $D(v_1,v_2)>(1+\mu) D(v_3,v_4)$ and returns an adversarial answer if $\frac{1}{1+\mu} D(v_3,v_4)\leq D(v_1,v_2)\leq (1+\mu) D(v_3,v_4)$. We give a brief comparison of our results with \citet{GRS2024} below, and in Sections \ref{sec:compare-adv-weak} and \ref{sec:compare-weak-adv}, we give detailed comparisons of our results with those of \citet{GRS2024}.

\begin{table}[htbp]
\centering
\footnotesize
\setlength{\tabcolsep}{5pt}
\renewcommand{\arraystretch}{0.75}

\begin{tabular}{|l|l|c|c@{\hspace{14pt}}|c|c|}
\hline
\multirow{2}{*}{\textbf{Problem}} & \multirow{2}{*}{}
& \multicolumn{2}{c|}{\textbf{General Metric}}
& \multicolumn{2}{c|}{\textbf{Bounded Doubling Dimension}} \\
\cline{3-6}
& & \textbf{This Work} & \textbf{\citet{GRS2024}} & \textbf{This Work} & \textbf{\citet{GRS2024}} \\
\hline

\multirow{3}{*}{$k$-means}
  & AF & $(O(c^2), O(1))$ & $O(c^{16})$ & $O(1)$ & $O(1)$ \\
  & SO & $0$ & $O(k^2 \log^6 n)$ & $\tilde{O}(k^2 \log^2 n)$ & $\tilde{O}(k^2 \log^8 n)$ \\
  & WO & $O(c^2 nk)$ & $O(nk\log^3 n)$ & $\tilde{O}(nk \log n)$ & $\tilde{O}(nk \log^4 n)$ \\

\hline

\multirow{3}{*}{$k$-center}
  & AF & $2c$ & $O(c^{13})$ & $2+\eps$ & $2+\eps$ \\
  & SO & $0$ & $0$ & $\tilde{O}(k^2)$ & $\tilde{O}(k^2 \log^2 n)$ \\
  & WO & $O(nk)$ & $\tilde{O}((n+k^3)\log^2 n)$ & $\tilde{O}(nk)$ & $\tilde{O}(nk \log^2 n)$ \\

\hline
\end{tabular}
\caption{AF, SO, WO denote the approximation factor, the number of strong oracle queries, and the number of weak oracle queries, respectively. $\tilde{O}$ hides dependency on $c,\eps, ddim$.}
\label{tab:compare-adv-weak} 
\end{table}

First, we compare our results with our results with \citet{GRS2024} for the scenario where the adversarial quadruplet oracle queries can be simulated using our weak oracle queries. When $c\sim 1+\mu$, one adversarial quadruplet query can be simulated using two weak oracle queries (Lemma \ref{lem:simulate-adv-oracle}). We compare these results using the number of strong oracle (SO) and weak oracle (WO) queries, and show them in Table \ref{tab:compare-adv-weak}. For these comparisons, we use both $c=1+\mu$ and $ddim$ to be constants. In the following, we highlight the main differences.

\begin{itemize}
	\item $k$-means in general metric spaces: \citet{GRS2024} gives a $O(c^{16})$-approximation using $O(k^2 \log^6 n)$ strong oracle queries\footnote{\citet{GRS2024} does not mention dependency of $\mu$ in the $O(1)$ approximation factor or in the query complexity for the $k$-means result.}. In contrast, we show that Oversampling $k$-means++ of \citet{ADK2009} can be adapted to give a $(O(c^2),O(1))$-bi-criteria approximation for $k$-means using only $O(c^2 nk)$ weak oracle queries.
	\item $k$-center in general metric spaces: \citet{GRS2024} gives a $O(c^{13})$-approximation using $O((nk+k^3) \log^2 n)$ weak oracle queries. We argue that Gonzalez's algorithm gives a $2c$-approximation using only $O(nk)$ weak oracle queries.
	\item $k$-center in bounded doubling dimensional metric spaces: \citet{GRS2024} gives a $(2+\eps)$-approximation using $\tilde{O}(k^2 \log^2n)$ strong oracle queries. Our $k$-center algorithm gives a $2+\eps$-approximation using $\tilde{O}(k^2)$ strong oracle queries.
	\item $k$-means in bounded doubling dimensional metric spaces: \citet{GRS2024} gives a $O(1)$-approximation using $\tilde{O}(k^2\log^8n)$ strong oracle queries. We give a $O(1)$-approximation for $k$-means using $\tilde{O}(k^2\log^2n)$ strong oracle queries.
\end{itemize}

We show that in metric spaces with bounded doubling dimension and bounded aspect ratio, our weak oracle can be simulated using adversarial quadruplet oracle queries of \cite{GRS2024} and a small number of strong distance queries. In particular, given access to an adversarial quadruplet oracle with noise $c \sim 1+ \mu$, Lemma \ref{lem:simulate-weak-oracle} shows that one can simulate weak oracle queries with distortion factor $(1+\mu)^4$ using $O(n\log n)$ adversarial quadruplet oracle queries and $O(\log^2 n)$ strong oracle queries. We describe this in detail in Section~\ref{sec:compare-weak-adv}. Next, we compare our results with those of \citet{GRS2024}, where our weak oracle queries are simulated using the adversarial quadruplet oracle queries. Table~\ref{tab:compare-weak-toadv} compares our algorithmic results with those of \citet{GRS2024} in terms of the number of adversarial quadruplet queries (AO) and the number of strong oracle queries (SO). We set $c$ and $ddim$ to be constants in these comparisons.

\begin{table}[htbp]
\centering
\footnotesize
\setlength{\tabcolsep}{3.8pt}
\renewcommand{\arraystretch}{0.75}

\begin{tabular}{|l|l|c|c@{\hspace{14pt}}|c|c|}
\hline
\multirow{2}{*}{\textbf{Problem}} & \multirow{2}{*}{}
& \multicolumn{2}{c|}{\textbf{Bounded aspect ratio metric}}
& \multicolumn{2}{c|}{\textbf{Bounded ddim and aspect ratio metric}} \\
\cline{3-6}
& & \textbf{This Work} & \textbf{\citet{GRS2024}} & \textbf{This Work} & \textbf{\citet{GRS2024}} \\
\hline

\multirow{3}{*}{$k$-means}
  & AF & $O(c^8)$ & $O(c^{16})$ & $O(1)$ & $O(1)$ \\
  & SO & $O(k \log^2 n + k^2)$ & $O(k^2 \log^6 n)$ & $\tilde{O}(k \log^3 n + k^2)$ & $\tilde{O}(k^2 \log^8 n)$ \\
  & AO & $O(nk \log n)$ & $O(nk \log^3 n)$ & $\tilde{O}(nk \log^2 n)$ & $\tilde{O}(nk \log^4 n)$ \\

\hline

\multirow{3}{*}{$k$-center}
  & AF & $O(c^4)$ & $O(c^4)$ & $2+\eps$ & $2+\eps$ \\
  & SO & $O(k \log^2 n)$ & $O(k^2 \log^2 n)$ & $\tilde{O}((k \log^2 n + k^2))$ & $\tilde{O}(k^2 \log^2 n)$ \\
  & AO & $O(nk \log n)$ & $O(nk \log^3 n)$ & $\tilde{O}(nk \log n)$ & $\tilde{O}(nk \log^3 n)$ \\

\hline
\end{tabular}
\caption{AF, SO, AO denote the approximation factor, the number of strong oracle queries, and the number of adversarial quadruplet queries, respectively. $\tilde{O}$ hides dependency on $c,\eps,ddim$. We note that our results assume bounded aspect ratio, which is not required by \citet{GRS2024}.}
\label{tab:compare-weak-toadv}
\end{table}

\begin{itemize}
    \item $k$-means in general metric spaces: \citet{GRS2024} achieve a $O(c^{16})$-approximation using $O(k^2\log^6n)$ strong oracle queries, whereas we achieve an $O(c^8)$-approximation using $O(k\log^2 n+k^2)$ strong oracle queries.

    \item $k$-center in general metric spaces: \citet{GRS2024} achieve a $O(c^4)$-approximation using $O(k^2\log^2n)$ strong oracle queries. Using the additional bounded aspect ratio assumption, our results give a $O(c)^4$-approximation using $O(k\log^2n)$ strong oracle queries, hence, reducing the number of strong oracle queries by a factor of $k$.
    \item $k$-means in metric spaces with bounded doubling dimension: \citet{GRS2024} achieve a $O(1)$-approximation using $\tilde{O}(k^2 \log^8 n)$ strong oracle queries. We give a $O(1)$-approximation using $\tilde{O}(k\log^3 n+k^2)$ strong oracle queries.
    
    \item $k$-center in metric spaces with bounded doubling dimension: \citet{GRS2024} achieve a $2+\eps$ approximation using $\tilde{O}(k^2\log^2n)$ strong oracle queries. We give a $2+\eps$ approximation using $\tilde{O}((k\log^2n+k^2))$ strong oracle queries.
\end{itemize}



\section{Technical Overview} We begin by noting that running $k$-means++ for $k$-means or Gonzalez's algorithm for $k$-center using only weak oracle distances would give $O(c^2\log k)$ and $2c$-approximations, respectively. In this work, we aim to design algorithms with approximation factors independent of $c$. We first describe the main ideas for a constant factor bi-criteria approximation algorithm for $k$-means in general metric spaces using only weak oracle queries. We achieve this by adapting the Oversampling $k$-means++ algorithm of \citet{ADK2009} in the bi-metric framework. Oversampling $k$-means++ samples $O(k)$ centers following the $D^2$-sampling distributions in $O(k)$ iterations, and the sampled centers give a constant factor bi-criteria approximation for $k$-means with constant probability. The algorithm uses the invariant that either the current set of centers gives a good approximate solution or the algorithm samples a point from an {\em unsettled} optimal cluster with non-negligible probability. Since our algorithm only uses weak oracle queries, we cannot sample following the exact $D^2$-sampling distribution. Instead, our algorithms samples following a $\Tds$-distribution, constructed using the weak oracle distances such that given a set $C$ of centers, it samples a point $x\in X$ with probability proportional to $d(x,C)^2$. We run Oversampling $k$-means++ with this $\Tds$-sampling distribution. Since $\Tds$ uses the weak oracle distances, the modified algorithm may not satisfy the above invariant of sampling from an {\em unsettled} optimal cluster with non-negligible probability. We show that oversampling by another factor of $c^2$, Oversampling $k$-means++ with $\Tds$-distribution would give a constant factor bi-criteria approximation for $k$-means.

For the $k$-center problem in general metric spaces, we show a $\Omega(n)$ strong oracle query lower bound for any algorithm obtaining an approximation factor better than $c$. Hence, we focus on designing approximation algorithms for $k$-means and $k$-center problems in restricted metric spaces, in particular, on metric spaces with bounded doubling dimension and bounded aspect ratio. 

For metric spaces with bounded doubling dimension and bounded aspect ratio, we proceed as follows. First, we design an algorithm for the {\em approximate distance estimation} problem that given any two input points $x,y\in X$ and a parameter $\eps>0$, returns a $(1+\eps)$-estimate of $D(x,y)$. Once we have an algorithm for {\em approximate distance estimation}, we implement Oversampling $k$-means++ of \citet{ADK2009} and Gonzalez's algorithm for $k$-means and $k$-center problems, respectively. Next, we briefly describe our algorithms for {\em approximate distance estimation} in metric spaces with bounded doubling dimension and bounded aspect ratio.

We provide two algorithms for {\em approximate distance estimation}, one based on a well-separated pairs decomposition (WSPD) and the other based on a shortcut-reachable graph construction in the bi-metric framework. One natural idea for designing an algorithm in the bi-metric framework is as follows. One uses the {\em inexpensive} weak oracle queries extensively to build a data structure such that the parameters associated with this data structure are also related to parameters of a data structure constructed using the strong oracle queries. In this manner, it might be possible to extract valuable information about the problem using only weak oracle queries, and one typically uses strong oracle queries in order to come up with the final answer.

First, we describe our algorithm for {\em approximate distance estimation} in a metric space with doubling dimension $ddim$ and aspect ratio $\Delta$ using a WSPD-based construction. It is known that a $O(1/\eps)$-WSPD can be used to construct a spanner, a sparse weighted graph that preserves all pairwise distances within a $(1\pm\eps)$-factor \citep{sariel-wspd,sariel-book}. We observe that the distance estimates from a $O(1/\eps)$-WSPD constructed using the strong oracle can be obtained from a $O(c/\eps)$-WSPD constructed using the weak oracle. Hence, the problem reduces to constructing a $O(c/\eps)$-WSPD using the weak oracle. We adapt a net-based construction of WSPD by \citet{HRR25} in our algorithm.

\citet{IX2023} designed data structures for approximate nearest neighbours using a shortcut-reachable graph data structure. We show that it is possible to adapt the shortcut-reachable graph data structure to solve the {\em approximate distance estimation} problem as well. As before, we construct the data structure using the weak oracle queries, and only use strong oracle queries to obtain the final distance estimates.


%% file: related-work-main.tex
\section{Related Works}\label{sec:main-related} \citet{ASS2021} introduced two weak comparison oracles, the adversarial quadruplet oracle and the probabilistic quadruplet oracle. The adversarial oracle, which is closely related to our weak oracle, compares two distances correctly when they differ by more than a factor of $1+\mu$ and may return either answer otherwise. \citet{GRS2024} improved their $k$-center query complexity and developed $k$-median and $k$-means algorithms under both models. We compare these results with ours in Section~\ref{sec:quadruplet-comparison} in detail. \citet{BDJW2024} study $k$-clustering problems given access to a strong distance oracle and a probabilistic weak oracle that returns the correct answer independently with probability at least $1/2$. \citet{PBJ2026} improve the results of \citet{BDJW2024} for $k$-means and $k$-center problems. \citet{FJV2026} have improved the results of \citet{PBJ2026} for the $k$-center problem. \citet{ARSS2026} improve the results of \citet{BDJW2024} and gives bi-criteria approximation algorithms for $k$-clustering using only weak oracle queries of \citet{BDJW2024}. 

\citet{XSI2024} proposed a similar bi-metric framework with a ground-truth oracle returning $D(x,y)$ and a proxy oracle returning $d(x,y)$, where $d(x,y) \leq D(x,y) \leq c \cdot d(x,y)$, and studied the nearest neighbor problem in this model. Clustering problems with access to two oracles have also been studied by \citet{SANMRK2023}.


%% file: prelims-main.tex
\section{Preliminaries}\label{sec:prelims-main}

In the following, we provide some necessary definitions and lemma statements relevant for the main body of this work. In Section \ref{sec:appen-prelims}, we provide some more details, in particular, on well-separated pairs decomposition (WSPD) and shortcut-reachable graphs. We start by defining the $k$-means and $k$-center clustering problems.

\begin{defn}($k$-means problem) Given a set $X$ of $n$ points in a metric space $(\mathcal{X},D)$ and an integer $k$, the objective of the $k$-means problem is to return a set $C\subset \mathcal{X}$ of $k$ centers such that the cost function $\sum_{x\in X} D^2(x,C)$ is minimized. \end{defn}

\begin{defn}($k$-center problem) Given a set $X$ of $n$ points in a metric space $(\mathcal{X},D)$ and an integer $k$, the objective of the $k$-center problem is to return a set $C\subset \mathcal{X}$ of $k$ centers such that the cost function $\max_{x\in X} D(x,C)$ is minimized. \end{defn}



Let $C^*=\{C_1^*,\ldots,C_k^*\}$ be an optimal $k$-means clustering of $X$. For an optimal cluster $A\in C^*$, let $\mu_A$ denote its centroid and define $OPT(A)=\sum_{x\in A} D(x,\mu_A)^2$. Thus, $OPT=\sum_{A\in C^*} OPT(A)$. The cost of $A$ with respect to center set $C$ is given as $\Phi(A,C)=\sum_{x\in A}D(x,C)^2$, where $D(x,C)=\min_{c\in C} D(x,c)$. The cost with respect to weak oracle distances is given as $\tilde{\Phi}(A,C)=\sum_{x\in A}d(x,C)^2$, where $d(x,C)=\min_{c\in C} d(x,c)$. We define the notion of settled optimal clusters as follows. 

\begin{defn}[Settled clusters] An optimal cluster $A$ is said to be \emph{settled} with respect to center set $C$ if $\Phi(A,C)\leq 20 \cdot OPT(A)$, otherwise, it is \emph{unsettled}. \end{defn}

\citet{ADK2009} gives a $(O(1),O(1))$-bi-criteria approximation for $k$-means with constant probability. The algorithm, known as Oversampling $k$-means++ samples centers from a weighted distribution, known as the $D^2$-sampling distribution. Given a center set $C$, following the $D^2$-sampling distribution, a point $x\in \mathcal{X}$ is sampled with probability proportional to $D^2(x,C)$.

\begin{lem}(Oversampling $k$-means++ \cite{ADK2009})\label{lem:adk2009-main} Oversampling $k$-means++ gives a constant factor bi-criteria approximation for $k$-means with constant probability. \end{lem}

\citet{G1986} showed that choosing the $k$ farthest points as centers gives a $2$-approximation for $k$-center.

\begin{lem}($2$-approximation for $k$-center)\label{lem:gonzalez-main} There exists an algorithm that gives a $2$-approximation for $k$-center problem. \end{lem}

\paragraph{Well-separated pair decomposition (WSPD)} Let $X$ be a set of $n$ points in a metric space $(\mathcal{X},D)$. A pair decomposition of $X$ is a collection $W={(A_i,B_i)}_{i=1}^s$, where $A_i,B_i\subseteq X$ are nonempty, $A_i\cap B_i=\emptyset$, and $\bigcup_{i=1}^s(A_i\times B_i)=X\times X$. We say a pair-decomposition is $1/\eps$-well-separated pair decomposition (WSPD) if $\max\{diam_D(A_i),diam_D(B_i)\}\leq \eps D(A_i,B_i)$ for every $i$, where $D(A,B)=\min_{a\in A,b\in B}D(a,b)$. We state below the WSPD results used in our work \citep{sariel-wspd,sariel-book}.

\begin{lem}(Size of $1/\eps$-WSPD~\citep{HPM2006,HRR26})\label{lem:wspd-size-main} For any $0<\eps\leq 1$, one can construct a $1/\eps$-WSPD of size $O(n\cdot \eps^{-ddim})$ in expected time $O(2^{O(ddim)}n\log n + n \eps^{-ddim})$. \end{lem}

%% file: wkm++.tex
\section{Bi-criteria Approximation for $k$-means using weak oracle queries}\label{sec:appen-wkm++}
\begin{algorithm}[htb!]
\DontPrintSemicolon
\caption{Algorithm for $k$-means using weak oracle queries}
\label{alg:k-means-appen}
\SetKwInOut{Input}{Input}
\SetKwInOut{Output}{Output}
\Input{Dataset $X$, integer $k>0$, distortion parameter $c$, weak oracle distances $d(\cdot,\cdot).$}
\Output{A set of $O(c^2k)$ centers}

Let $c_1\in X$ be a center chosen uniformly at random. Let $C_1=\{c_1\}$. \tcc*[f]{\textcolor{blue}{Initial center}}\;
Set $t = O(c^2 k)$\;
\For{$i = 2$ \KwTo $t$}{
    Compute distribution $\Tds$ that samples $x\in X$ with probability proportional to $d(x,C_{i-1})^2$.\;
    Sample point $c_i$ following distribution $\Tds$.\tcc*[f]{\textcolor{blue}{Sample new centers following $\Tds$}}\;
    Update $C_i \gets C_{i-1} \cup \{c_i\}$.\;
}

\Return{$C_t$}
\end{algorithm}

Algorithm \ref{alg:k-means-appen} samples $t=O(c^2 k)$ centers as follows. In the first iteration, it samples a center $c_1$ uniformly at random from $X$. Let $C_{i-1}$ denote the set of sampled centers at the end of iteration $(i-1)$. For iteration $i$, Algorithm \ref{alg:k-means-appen} constructs a $\Tds$ distribution which samples any $x\in X$ with probability proportional to $d(x,C_{i-1})^2$. Let $C_t$ denote the set of sampled centers. Our main result in this section is stated as follows.


\begin{thm}\label{thm:appen-weak-bicriteria} Algorithm \ref{alg:k-means-appen} gives a $(O(c^2),O(1))$-bi-criteria approximation for $k$-means in general metric spaces with probability at least $1-\exp(-\frac{1}{128c^2})$ and uses $O(c^2nk)$ weak oracle queries. \end{thm}

Let $C^*=\{C_1^*,\ldots,C_k^*\}$ be an optimal $k$-means clustering of $X$. For an optimal cluster $A\in C^*$, let $\mu_A$ denote its centroid and define $OPT(A)=\sum_{x\in A} D(x,\mu_A)^2$. Let $r=\sqrt{OPT(A)/|A|}$. For $\alpha>1$, define the \emph{inner ring} of $A$ by $IR(A,\alpha)=\{x\in A:D(x,\mu_A)\leq\alpha r\}$. Let $C_{i-1}$ denote the set of centers at the start of iteration $i$. Consider any unsettled optimal cluster $A$ for which $\Phi(A,C_{i-1})>20\cdot OPT(A)$. Lemma \ref{lem:unsettle-settle} states that once a center from the inner ring $IR(A,\alpha)$ of $A$ is sampled for $\alpha=3$, the cluster $A$ becomes settled.

\begin{lem}(Similar to Lemma 2 of \citet{ADK2009}) \label{lem:unsettle-settle} If $C_i$ contains a point from $IR(A,\alpha)$, then $\Phi(A,C_i)\leq 2\cdot(1+\alpha^2)OPT(A)$. For $\alpha\leq 3$, we have $\Phi(A,C_i)\leq 20\cdot OPT(A)$. \end{lem}
\begin{proof}
\begin{align*}
    \Phi(A,C_i)&=\sum_{x \in A}D^2(x,C_i)\\
             &\leq \sum_{x \in A}D^2(x,c)                      &&\text{(for some }c \in IR(A,\alpha) \cap C_i)\\
             & \le \sum_{x \in A}2(D^2(x,\mu_A)+D^2(\mu_A,c)) && \text{(approximate triangle inequality for squared distances)}\\
             &=2\cdot OPT(A)+2\cdot \sum_{x \in A}D^2(\mu_A,c)\\
             &\le 2\cdot OPT(A)+2\cdot|A|(\alpha r)^2               && \text{(since}~c \in IR(A,\alpha))\\
             &= 2\cdot(1+\alpha^2)OPT(A)
\end{align*}
\end{proof}


We denote $C_{i-1}$ as the set of centers at the start of iteration $i$. Define $G_i=\{A\in C^*:\Phi(A,C_{i-1})\leq 20\cdot OPT(A)\}$ and $B_i=\{A\in C^*:\Phi(A,C_{i-1})>20\cdot OPT(A)\}$. The following lemma shows that either $C_{i-1}$ already gives a good approximate solution or sampling following distribution $\Tds$ chooses a point from the inner ring of an unsettled cluster with probability at least $1/32c^2$.

\begin{lem}(Similar to Lemma $1$ and $4$ of \cite{ADK2009}) \label{lem:appen-progress} Either $\Phi(X,C_{i-1})\leq 40\cdot OPT$, or the probability of sampling a point from the inner ring of an unsettled optimal cluster following $\Tds$-distribution is at least $1/32c^2$. \end{lem}

\begin{proof} Suppose $\Phi(X,C_{i-1}) > 40\cdot OPT$. The probability that a point $x\in IR(A,\alpha)$, where $A\in B_i$ is sampled following distribution $\Tds$ is as follows, where $\tilde{\Phi}(X,C_{i-1})=\sum_{x\in X} d(x,C_{i-1})^2$ denotes weak oracle cost of $X$ with respect to $C_{i-1}$.

\begin{eqnarray*}
&& \Pr\left[x\in\bigcup_{A\in B_i} IR(A,\alpha) \right]\\
&=&\frac{\sum_{A\in B_i}\tilde{\Phi}(IR(A,\alpha),C_{i-1})}
          {\tilde{\Phi}(X,C_{i-1})}\\
&\geq & \frac{1}{c^2} \frac{\sum_{A\in B_i}\Phi(IR(A,\alpha),C_{i-1})}
          {\Phi(X,C_{i-1})}\\
&=& \frac{1}{c^2} \sum_{A\in B_i} \frac{\Phi(A,C_{i-1})}
          {\Phi(X,C_{i-1})} \frac{\Phi(IR(A,\alpha),C_{i-1})}
          {\Phi(A,C_{i-1})}\\
&\geq & \frac{1}{c^2} (1-\frac{\sum_{A\in G_i} \Phi(A,C_{i-1})}{\Phi(X,C_{i-1})}) \frac{(3-\alpha)^2}{20} (1-\frac{1}{\alpha^2})  \\
&\geq& \frac{1}{c^2} (1-\frac{20\cdot \sum_{A\in G_i}OPT(A)}{\Phi(X,C_{i-1})}) \frac{(3-\alpha)^2}{20} (1-\frac{1}{\alpha^2}) \\
&\geq& \frac{1}{c^2} (1-\frac{20\cdot OPT}{40\cdot OPT}) \frac{(3-\alpha)^2}{20} (1-\frac{1}{\alpha^2})  \\
&\geq& \frac{1}{2c^2} \frac{(3-\alpha)^2}{20} (1-\frac{1}{\alpha^2}).
\end{eqnarray*}

The second inequality follows from Lemma $4$ of \cite{ADK2009} that shows that for any point $x$ sampled using $D^2$-sampling, we have $\Pr[x\in IR(A,\alpha)|x\in A, A\in B_i]\geq \frac{(3-\alpha)^2}{20}\cdot (1-\frac{1}{\alpha^2})$. Combining this with the above, we get $\Pr[x\in\bigcup_{A\in B_i} IR(A,\alpha)]\geq \frac{1}{2c^2} \cdot \frac{(3-\alpha)^2}{20}\cdot (1-\frac{1}{\alpha^2})\geq \frac{1}{32c^2}$ for $\alpha=3/2$.
\end{proof}


We complete the analysis using a martingale argument from \cite{ADK2009}.

\begin{defn} A sequence of real-valued random variables $J_0,J_1,\ldots,J_t$ is called a super-martingale if for every $i>1$, $\EE[J_i|J_0,\ldots,J_{i-1}]\leq J_{i-1}$. \end{defn}

\begin{thm}(Azuma-Hoeffding inequality)\label{thm:azuma} Let $J_0,J_1,\ldots,J_t$ be a super-martingale with $J_{i+1}-J_i\leq 1$ for all $i$. Then, $\Pr[J_t\geq J_0+\delta]\leq \exp(-\delta^2/2t)$. \end{thm}

We define an indicator random variable $X_i$ that takes value $1$ if the number of unsettled optimal clusters remain unchanged during iteration $i$. We have $\Pr[X_i=0]\geq p=1/32c^2$ and $\EE[X_i]\leq 1-1/32c^2$. Let $J_i=\sum_{j=1}^i (X_j-(1-p))$. Then, $J_{i+1}-J_i\leq 1$, and $\EE[J_i|J_0,\ldots,J_{i-1}]=\EE[J_{i-1}+X_i-(1-p)|J_0,\ldots,J_{i-1}]=J_{i-1}+\EE[X_i|J_0,\ldots,J_{i-1}]-(1-p)\leq J_{i-1}$. This implies that $J_1,J_2,\ldots,J_t$ forms a super-martingale. Using Theorem \ref{thm:azuma}, $\Pr[J_t\geq J_0+\delta]\leq \exp(-\delta^2/2t)$. This gives $\Pr[\sum_{i=1}^t (1-X_i)\geq pt-\delta]\geq 1-\exp(-\delta^2/2t)$. Choosing $t=(k+\sqrt{k})/p$ and $\delta=\sqrt{k}$, we get $\Pr[\sum_{i=1}^t (1-X_i)\geq k]\geq 1-\exp(-p/4)= 1-\exp(-\frac{1}{128c^2})$. For each sampled center, Algorithm \ref{alg:k-means-appen} makes $n$ weak oracle queries. Hence, Algorithm \ref{alg:k-means-appen} gives a $O((c^2),O(1))$-bi-criteria approximation for $k$-means in general metric spaces with probability at least $1-\exp(-\frac{1}{128c^2})$ and uses $O(c^2nk)$ weak oracle queries.

%% file: wspd.tex
\section{Algorithmic results in bi-metric framework using WSPD} \label{sec:wspd}

\subsection{Algorithm for Approximate Distance Estimation} \label{sec:wspd-dist} 

In this section, we describe an algorithm in the bi-metric framework for approximate distance estimation that uses only a small number of strong oracle queries. The algorithm exploits the following idea that relates a $1/\bar{\eps}$-WSPD constructed using the weak oracle with a $1/\eps$-WSPD constructed using the strong oracle, where $\eps$ and $\bar{\eps}$ are related. Section~\ref{sec:wspd-appen} presents the WSPD-based algorithm for $k$-center and the omitted proofs of this section.

\begin{claim}\label{claim:ws_wspd} A $c/\eps$-WSPD constructed with the weak oracle behaves as a $1/\eps$-WSPD with respect to the strong oracle $D$. \end{claim}

\begin{proof} Let $W=\{(A_1,B_1),(A_2,B_2),\ldots,(A_s,B_s)\}$ be a $c/\eps$-WSPD with respect to $d$. Fix any pair $(A_i,B_i)\in W$. Let $diam_d(A_i)$ and $diam_D(A_i)$ denote the diameter of $A_i$ with respect to $d$ and $D$, respectively. Similarly, define $diam_d(B_i)$ and $diam_D(B_i)$. Let $d(A_i,B_i)$ and $D(A_i,B_i)$ denote the closest pair distances between points in $A_i$ and $B_i$ with respect to $d$ and $D$. Since $W$ is a $c/\eps$-WSPD with respect to $d$, we have $\max\{diam_d(A_i),diam_d(B_i)\} \leq (\eps/c) \cdot d(A_i,B_i)$. Choose $a \in A_i$ and $b \in B_i$ such that $d(A_i,B_i)=d(a,b)$. Choose $a' \in A_i$ and $b' \in B_i$ such that $D(A_i,B_i)=D(a',b')$. Choose $c'$ and $d'$ such that $\max\{diam_D(A_i),diam_D(B_i)\} = D(c',d')$. Now, using $D(x,y) \leq d(x,y) \leq c \cdot D(x,y)$, we have $D(c',d') \leq d(c',d') \leq max\{diam_d(A_i),diam_d(B_i)\} \leq (\eps/c) \cdot d(a,b)$. Since $d(a,b) \leq d(a',b')$, we get $ D(c',d') \leq (\eps/c)\cdot d(a',b')$. Again, using $d(a',b') \leq c \cdot D(a',b')$, we obtain $ D(c',d') \leq \eps \cdot D(a',b')$. Therefore, $\max\{diam_D(A_i),diam_D(B_i)\} \leq \eps \cdot D(A_i,B_i)$. Since the pair $(A_i,B_i)$ was arbitrarily chosen, the result holds for all pairs in $W$. Hence, $W$ is a $1/\eps$-WSPD with respect to $D$. \end{proof}

The algorithm for approximate distance estimation works as follows. First, we construct a $4c/\eps$-WSPD of $X$ using the weak oracle. Using Claim~\ref{claim:ws_wspd}, the above gives us a $4/\eps$-WSPD with respect to the strong oracle. For every pair $(A_i,B_i)$ in the WSPD, we choose arbitrary representatives $a_i\in A_i$ and $b_i\in B_i$, and query the strong oracle for $D(a_i,b_i)$. By the definition of a WSPD, for every pair $(x,y)\in X\times X$ with $x\neq y$, there exists a WSPD pair $(A_i,B_i)$ such that $x\in A_i$ and $y\in B_i$. We estimate the distance between $x$ and $y$ as $\widetilde{d}(x,y)=d(x,a_i)+D(a_i,b_i)+d(b_i,y)$. Below, we state the formal guarantee of this algorithm.

\begin{thm}\label{thm:dist-est-wspd} Given a set $X$ of $n$ points in a metric space with doubling dimension $ddim$, one can compute, for any pair $(x,y)\in X\times X$, a distance estimate $\widetilde{d}(x,y)$ such that $\widetilde{d}(x,y)\leq (1+\eps)D(x,y)$ using $O((4c)^{ddim_W}\cdot \eps^{-ddim_W}\cdot n)$ strong oracle queries, where $ddim_W\leq ddim \cdot \log 2c$. \end{thm}

\begin{proof} Using Lemma~\ref{lem:wspd-size-main}, a $4c/\eps$-WSPD of $X$ constructed using the weak oracle contains $O((4c)^{ddim_W}\cdot \eps^{-ddim_W}\cdot n)$ pairs, where $ddim_W$ denotes the doubling dimension of the weak oracle metric. We argued earlier that $ddim_W\leq ddim\cdot \log 2c$. Next, we state the claim that the distance estimates $\widetilde{d}(x,y)$ give a $(1+\eps)$-approximation of $D(x,y)$ for any $(x,y)$ and prove it as Claim \ref{claim:dist-est-wspd} in Section~\ref{sec:wspd-appen}.

\begin{claim} For every $(x,y)\in X\times X$, we have $\widetilde{d}(x,y)\leq (1+\eps) D(x,y)$. \end{claim}

Since the algorithm makes exactly one strong oracle query for each pair in the $4c/\eps$-WSPD constructed using the weak oracle, and the $4c/\eps$-WSPD contains $O((4c)^{ddim_W}\cdot \eps^{-ddim_W}\cdot n)$ pairs, the total number of strong oracle queries is $O((4c)^{ddim_W}\cdot \eps^{-ddim_W}\cdot n)$, where $ddim_W\leq ddim\cdot \log 2c$. 

\end{proof}

\subsection{Algorithm for $k$-means}\label{sec:k-means-wspd}

Given a fixed $x\in X$, we first describe how to estimate distances from $x$ to all other points in $X$ using a small number of strong oracle queries. We construct a $2c/\eps$-WSPD using queries to the weak oracle. Using Claim \ref{claim:ws_wspd}, this gives a $2/\eps$-WSPD with respect to the strong oracle. For a fixed $x\in X$, we consider all pairs $(A_i,B_i)$ such that $x\in A_i$ or $x\in B_i$. The WSPD construction ensures that there are at most $O((2c)^{ddim_W}\cdot\eps^{-ddim_W}\cdot\log(\Delta_W))$ such pairs \citep{HRR26,sariel-book}. For each such pair $(A_i,B_i)$, let $S_i$ denote the side that does not contain $x$. We choose an arbitrary representative $y_i\in S_i$ and query $D(x,y_i)$ using the strong oracle. For every $z\in S_i$, we define $\widetilde{d}(x,z)=D(x,y_i)+d(y_i,z)$. Since WSPD pairs cover all input pairs, this procedure estimates the distance from $x$ to every $z\in X\setminus{x}$. 

\begin{claim}\label{claim:wspd-km-dist} For every $x,z\in X$, the following holds: $D(x,z)\leq \widetilde{d}(x,z) \leq(1+\eps) D(x,z)$. \end{claim}

\begin{proof} The claim is immediate for $x=z$. Otherwise, let $(A_i,B_i)$ be the pair used to estimate $\widetilde{d}(x,z)$, and suppose, without loss of generality, that $x\in A_i$ and $y_i,z\in B_i$. We can write $d(y_i,z)\leq(\eps/(2c))d(x,z)\leq(\eps/2)D(x,z)$. For the lower bound, the triangle inequality and $D(y_i,z)\leq d(y_i,z)$ imply $D(x,z)\leq D(x,y_i)+d(y_i,z)=\widetilde{d}(x,z)$. For the upper bound, $\widetilde{d}(x,z)\leq D(x,z)+D(z,y_i)+d(y_i,z)\leq D(x,z)+2d(y_i,z)\leq(1+\eps)D(x,z)$. \end{proof}

Hence, estimating distances from a fixed point to all other points requires only one strong oracle query for each WSPD pair containing that point, and overall $O((2c)^{ddim_W}\cdot\eps^{-ddim_W}\cdot\log(\Delta_W))$ strong oracle queries, where $ddim_W\leq ddim\cdot \log 2c$ and $\Delta_W\leq c\cdot \Delta$.

\begin{algorithm}[htb!]
\DontPrintSemicolon
\caption{Algorithm for $k$-means using WSPD}
\label{alg:wspd-wspd-km}
\SetKwInOut{Input}{Input}
\SetKwInOut{Output}{Output}
\Input{Dataset $X$, number of centers $m=O(k)$, and parameter $\eps$}
\Output{A set $C'$ of $k$ centers}

Set $\bar{\eps}=\eps/(2c)$.\;
Construct a $1/\bar{\eps}$-WSPD using weak oracle distances.\;
Choose $c_1$ uniformly at random from $X$ and set $C=\{c_1\}$.\;
Compute $\widetilde{d}(x,C)$ for all $x\in X$.\;

\For{$i=2$ \KwTo $m$}{
    Sample point $x$ as center $c_i$ with probability proportional to $\widetilde{d}(x,C)^2$.\;    
    Update $C\gets C\cup\{c_i\}$.\;
    Compute $\widetilde{d}(x,c_i)$ for all $x\in X$ and use this to update $\widetilde{d}(x,C)$.\;
}
Assign each point $x\in X$ to its closest center in $C$\;
Let $C'$ be a constant factor approximation obtained by running (\cite{MP2004}) on the weighted instance constructed above.\;
\Return{$C'$}
\end{algorithm}

Algorithm~\ref{alg:wspd-wspd-km} implements Oversampling $k$-means++ using a WSPD decomposition in the bi-metric framework. We first construct a $1/\bar{\eps}$-WSPD using the weak oracle, where $\bar{\eps}=\eps/(2c)$. We then choose the first center $c_1$ uniformly at random from $X$ and set $C=\{c_1\}$. We estimate the distances from $c_1$ to all input points using Claim~\ref{claim:wspd-km-dist}. For every $x\in X$, we maintain $\widetilde d(x,C)=\min_{z\in C}\tilde d(x,z)$ and sample the next center with probability proportional to $\widetilde{d}(x,C)^2$. For each sampled center $c_i$, we estimate the distance from $c_i$ to other points in $X$ and use these to update $\widetilde{d}(x,C)$ for all $x$. We repeat this process until $m$ centers have been selected. Using Claim~\ref{claim:wspd-km-dist}, the distance estimates satisfy $D(x,C)\leq\widetilde d(x,C)\leq(1+\eps)D(x,C)$. Thus, these estimates can be viewed as answers from a different weak oracle with a distortion factor $c'\leq (1+\eps)$. Using Theorem~\ref{thm:appen-weak-bicriteria}, $O((1+\eps)^2k)$ centers sampled using $\widetilde{d}(x,C)^2$ distances give a $O(1)$-approximation for $k$-means with constant probability. Since $(1+\eps)^2\leq 4$ for $0<\eps\leq 1$, it suffices to sample only $O(k)$ centers. Each of these $O(k)$ iterations uses at most $O((2c)^{ddim_W}\eps^{-ddim_W}\log(\Delta_W))$ strong oracle queries, and hence, overall Algorithm~~\ref{alg:wspd-wspd-km} uses $O(k(2c)^{ddim_W}\eps^{-ddim_W}\log(\Delta_W))$ strong oracle queries, where $ddim_W\leq ddim\cdot \log 2c$ and $\Delta_W\leq c\cdot \Delta$.

Once we have a $(O(1),O(1))$-bi-criteria approximation for $k$-means, we can construct a weighted instance where each $x\in X$ is assigned to the closest center in $C$. Since we use $(1+\eps)$-approximate distances for this assignment process, we lose another constant factor in the construction of the weighted instance. Running any $O(1)$-factor approximation algorithm such as \citet{MP2004} on this weighted instance gives us a $O(1)$-approximation for $k$-means. We state the algorithmic result for $k$-means as follows.

\begin{thm}\label{thm:k-means-bddbar} For $0<\eps \leq 1$, Algorithm~\ref{alg:wspd-wspd-km} returns a constant factor approximation with constant probability for $k$-means in a metric space of doubling dimension $ddim$ and aspect ratio $\Delta$ using $O(k(2c)^{ddim_W}\eps^{-ddim_W}\log(\Delta_W)+k^2)$ strong oracle queries, where $ddim_W\leq ddim\cdot \log 2c$ and $\Delta_W\leq c\cdot \Delta$. \end{thm}

%% file: exp-main.tex
\section{Experimental Results}\label{sec:exp}

We implement our bi-criteria approximation algorithms for $k$-means, and algorithms for $k$-means using WSPD and shortcut-reachable graph based approaches on synthetic and real-world datasets. The bi-criteria approximation algorithm uses only weak oracle queries and the other algorithms use both weak and strong oracle queries. The {\em approximate distance estimation} subroutine uses either an $\alpha$ shortcut-reachable graph or a $1/\eps$-WSPD. Our experiments study the quality of the solutions and the required number of strong oracle queries. For the bi-criteria approximation algorithm, we vary the number of sampled centers and report the approximation factors obtained using those centers. For the $\alpha$-shortcut reachable graph and $1/\eps$-WSPD-based algorithms, we vary $\alpha$ and $\eps$ to study the tradeoff between the approximation factors and the number of strong oracle queries. We present the experimental results on the bi-criteria approximation algorithm below and all the other experimental results can be found in Section \ref{sec:appen-exp}.

\paragraph{Experimental setup} All experiments were conducted on a server with four Intel Xeon E$7$-$4850$ v$4$ processors running at $2.10$ GHz, with $64$ CPU cores in total. The system has $1.5$ TB of main memory and an $x86\_64$ architecture, with four NUMA nodes containing $16$ cores each.

\paragraph{Datasets} We run our algorithms on both synthetic and real-world datasets. The synthetic datasets are generated using a Gaussian mixture model (GMM). We construct two synthetic datasets with $n=20,000$ points, and the dimension $t \in \{10, 20\}$. We set the number of clusters $k$ equal to the dimension $t$. The points for the $i$-th cluster are drawn from a Gaussian distribution $\mathcal{N}(\mu^{(i)}, I)$ with an identity covariance matrix, where the mean vector $\mu^{(i)}$ is defined such that $\mu^{(i)}[i]=10^2$ and $\mu^{(i)}[j]=0$ for all $j \neq i$. This ensures that the points within the same cluster are close to each other, while the optimal clusters remain well separated.

For experiments on real-world datasets, we use the MNIST training set \citep{D2012,MH2008}, which contains $n=60{,}000$ grayscale images of handwritten digits. Each image has $28 \times 28$ pixels. We set $k=10$ to match the ten digit classes. We use $t$-SNE to embed the images in $t=2$ dimensions and take these embedded points as input to our clustering problems. This choice is motivated by the well-separated clusters observed in a two-dimensional t-SNE embedding of MNIST \citep{BDJW2024}.

\paragraph{Baselines in our experiments} For each dataset, we compute the pairwise Euclidean distance matrix in the original feature space. The strong oracle answers queries using this matrix. For experiments on $k$-means clustering, we use the average cost of $k$-means++ \citep{AV2007} over ten runs with the actual distances as the baseline. For results on the bi-criteria approximation, the baseline uses $k$ centers, while our algorithm samples more than $k$ centers.

\paragraph{Construction of weak oracle} We construct the weak oracle in our experiments using a Gaussian random projection of the input points. For the experiments on synthetic datasets, we construct two different weak oracles. We project the synthetic datasets into two and one dimensional subspaces, respectively, and compute the pairwise Euclidean distances in these projected spaces. These distances correspond to two of our weak oracle distances. For MNIST with $t$-SNE embedding, we project into one dimensional subspace using Gaussian random projection, and compute the Euclidean distances in this subspace and these distances provide weak oracle answers for experiments on MNIST. Since we are projecting the points into low dimensional spaces, most of the distances are shrinking. Even though our theoretical results assume that the weak oracle increases distances by a factor of at most $c$, we observe in the experiments, even if the weak oracle distances are allowed to be increased or decreased, the algorithms perform well in practice. We discuss this further in Remark~\ref{remark:small-dist}.


\paragraph{Experimental results for bi-criteria approximation for $k$-means:} We implement our bi-criteria approximation Algorithm \ref{alg:k-means-appen} on synthetic datasets and real world datasets, and report the number of centers along with the corresponding approximation factor. The approximation factor in our experiments is computed as the ratio of the (strong oracle) cost of the $k$-means solution obtained by Algorithm \ref{alg:k-means-appen} and the cost of our baseline that uses only $k$ centers. We vary the number of the sampled centers and report how the approximation factor changes. 


Table~\ref{tab:n20k-sbm-k10-main} shows our experimental results for the synthetic dataset with $n=20,000$ and $k=20$. The weak oracle approximation factor for $k$-means in the one-dimensional projected space is $123.38$, where as for the two-dimensional projected space, it is $44.11$. Our experimental results show that by sampling slightly more than $k$ centers, the performance improves significantly. We observe that $1.75k$ centers are enough to get an approximation factor of $0.9$ for the two-dimensional projected space, where as one requires $6k$ centers to get an approximation factor of $0.69$ in the one-dimensional projected space.



\begin{table}[H]
    \centering
    \footnotesize
    \setlength{\tabcolsep}{6pt}
    \renewcommand{\arraystretch}{1.4}
    \begin{adjustbox}{max width=\columnwidth}
    \begin{tabular}{|l||c|c|c|c||c|c|c|c|}
        \hline
        $n=20000,k=20$
        & \multicolumn{4}{c||}{\makecell{Projected dimension two, weak oracle \\ approximation for $k$-means = $44.11$}} 
        & \multicolumn{4}{c|}{\makecell{Projected dimension one, weak oracle \\approximation for $k$-means = $123.38$}} \\
        \hline
        Number of centers
        & $1.1k$ & $1.25k $ & $1.65k$ &$1.75k$
        & $1.25k $ & $2.75k$ & $5.5k$ & $6k$ \\
        \hline
        Mean approximation factor
        & $32.13$ & $10.56$ & $5.68$ & $0.9$
        & $65.58$ & $10.33$ & $3.08$ & $0.69$\\
        \hline
        Std.\ dev.\ of approx.\ factor
        & $18.73$ & $11.75$ & $9.55$ & $0.03$
        & $21.46$ & $15.83$ & $7.17$ & $0.012$\\
        \hline
    \end{tabular}
    \end{adjustbox}
    \caption{Experimental results of Algorithm~\ref{alg:k-means-appen} on synthetic datasets with $n=20000$ and $k=20$}
    \label{tab:n20k-sbm-k20-main}
\end{table}

Table~\ref{tab:n20k-sbm-k10-main} shows the results of our bi-criteria approximation for $k$-means on the synthetic dataset with $n=20,000$ and $k=10$. Weak oracle approximation factor for $k$-means in the one-dimensional projected space is $194.55$, whereas in the two-dimensional projected space it is $49.23$. Overall, our experimental results show that when the weak oracle distortion is high, one needs to sample more centers to achieve a good approximation compared to the scenario where the distortion is low.


\begin{table}[H]
    \centering
    \footnotesize
    \setlength{\tabcolsep}{6pt}
    \renewcommand{\arraystretch}{1.4}
    \begin{adjustbox}{max width=\columnwidth}
    \begin{tabular}{|l||c|c|c|c||c|c|c|c|}
        \hline
        $n=20000,k=10$
        & \multicolumn{4}{c||}{\makecell{Projected dimension two, weak oracle \\ approximation for $k$-means = $49.23$}} 
        & \multicolumn{4}{c|}{\makecell{Projected dimension one, weak oracle \\approximation for $k$-means = $194.55$}} \\
        \hline
        Number of centers
        & $1.1k$ & $1.2k $ & $1.3k$ &$1.5k$
        & $1.5k $ & $2.3k$ & $4k$ & $4.5k$ \\
        \hline
        Mean approximation factor
        & $10.56$ & $10.62$ & $0.91$ & $0.87$
        & $106.52$ & $29.50$ & $10.16$ & $0.63$\\
        \hline
        Std.\ dev.\ of approx.\ factor
        & $28.79$ & $29.12$ & $0.05$ & $0.05$
        & $51.80$ & $43.90$ & $28.50$ & $0.034$\\
        \hline
    \end{tabular}
    \end{adjustbox}
    \caption{Experimental results of Algorithm~\ref{alg:k-means-appen} on synthetic datasets with $n=20000$ and $k=10$}
    \label{tab:n20k-sbm-k10-main}
\end{table}

Table~\ref{tab:mnist-km-bicriteria-main} reports the bi-criteria approximation results for $k$-means on the $2$-dimensional $t$-SNE embedding of MNIST. Using a $1$-dimensional Gaussian projection of this embedding, the weak oracle achieves an approximation factor of $1.45$ for $k$-means.
\begin{table}[H]
    \centering
    \footnotesize
    \setlength{\tabcolsep}{6pt}
    \renewcommand{\arraystretch}{1.4}
    \begin{adjustbox}{max width=\columnwidth}
    \begin{tabular}{|l||c|c|c|c|}
        \hline
        MNIST with t-SNE 2D, $n=60,000$
        & \multicolumn{4}{c|}{\makecell{Projected dimension one, weak oracle  approximation \\ factor for $k$-means = $1.45$}} \\
        \hline
        Number of centers
        & $1.1k$ & $1.2k$ & $1.3k$ & $1.4k$ \\
        \hline
        Mean approximation factor
        & $1.259$ & $1.076$ & $1.012$ & $0.890$ \\
        \hline
        Std.\ dev.\ of approx.\ factor
        & $0.452$ & $0.156$ & $0.277$ & $0.149$ \\
        \hline
    \end{tabular}
    \end{adjustbox}
    \caption{Experimental results of Algorithm~\ref{alg:k-means-appen} on MNIST with projected dimension one}
    \label{tab:mnist-km-bicriteria-main}
\end{table}

%% file: appen-prelims.tex
\section{Preliminaries}\label{sec:appen-prelims}

\subsection{Clustering problems and algorithms}

We start by defining the $k$-means and $k$-center clustering problems.

\begin{defn}($k$-means problem) Given a set $X$ of $n$ points in a metric space $(\mathcal{X},D)$ and an integer $k$, the objective of the $k$-means problem is to return a set $C\subset \mathcal{X}$ of $k$ centers such that the cost function $\sum_{x\in X} D^2(x,C)$ is minimized. \end{defn}

\begin{defn}($k$-center problem) Given a set $X$ of $n$ points in a metric space $(\mathcal{X},D)$ and an integer $k$, the objective of the $k$-center problem is to return a set $C\subset \mathcal{X}$ of $k$ centers such that the cost function $\max_{x\in X} D(x,C)$ is minimized. \end{defn}

\begin{defn}($k$-center cost problem)
Given a set $X$ of $n$ points in a metric space $(\mathcal{X}, D)$ and an integer $k$, let $OPT = \min_{C \subseteq \mathcal{X}, |C| \le k} \max_{x \in X} D(x, C)$ denote the optimal $k$-center cost. The objective of the $k$-center cost problem is to return a number \emph{kc} such that $OPT \le \emph{kc} \le O(1) \cdot OPT$.
\end{defn}
\begin{defn}($k$-means cost problem)
Given a set $X$ of $n$ points in a metric space $(\mathcal{X}, D)$ and an integer $k$, let $OPT = \min_{C \subseteq \mathcal{X}, |C| \le k} \sum_{x \in X} D^2(x, C)$ denote the optimal $k$-means cost. The objective of the $k$-means cost problem is to return a number \emph{km} such that $OPT \le \emph{km} \le O(1) \cdot OPT$.
\end{defn}

Next, we state the notion of a bi-criteria approximation used in this work.

\begin{defn}[$(\alpha,\beta)$-bi-criteria approximation] An algorithm is an $(\alpha,\beta)$-bi-criteria approximation for $(k,z)$-clustering problem if it returns at most $\alpha k$ centers with clustering cost at most $\beta$ times the optimal $(k,z)$-clustering cost using $k$ centers. \end{defn}

We use a non-uniform sampling-based algorithm for $k$-means clustering. This distribution is also known as the $D^2$-sampling distribution, defined next.

\begin{defn}[$D^2$-distribution] Given a center set $C$, the $D^2$-distribution assigns  probability $\frac{D(x,C)^2}{\sum_{y\in X}D(y,C)^2}$ to any point $x\in X$. \end{defn}


Next, we mention a result of \citet{ADK2009} that gives a constant factor bi-criteria approximation for $k$-means with constant probability. The algorithm of \citet{ADK2009}, known as the {\em Oversampling $k$-means++ algorithm}, samples $O(k)$ centers using $D^2$ sampling distributions and returns a $(O(1),O(1))$-bi-criteria approximation for $k$-means with constant probability \citep{AV2007,ADK2009}. 

\begin{lem}(Guarantee of Oversampling $k$-means++ \citep{ADK2009})\label{lem:appen-adk2009-appen} Oversampling $k$-means++ samples $O(k)$ centers using $D^2$-sampling distributions in $O(k)$ iterations. It runs in $O(ndk)$ time to return $O(k)$ centers and gives a constant factor bi-criteria approximation for $k$-means with constant probability. \end{lem}

Next, we state a $2$-approximation result for $k$-center problem \citep{G1986}. \citet{G1986} showed that choosing $k$ farthest points as centers gives a $2$-approximation for $k$-center.

\begin{lem}($2$-approximation for $k$-center)\label{lem:appen-gonzalez-appen} There exists an algorithm running in time $O(ndk)$ that gives a $2$-approximation for $k$-center problem. \end{lem}

The diameter $diam_D(X)$ of a set $X$ with respect to metric $D$ is the maximum distance between any two points in $X$. The aspect ratio of $X$ is given as $\Delta=diam_D(X)/\min_{x,y\in X,x\neq y}D(x,y)$. We say that the aspect ratio is polynomially bounded if $\Delta\leq n^{O(1)}$. We use the notion of doubling dimension of a metric space in our work. We define it as follows.

\begin{defn}[Doubling dimension] The doubling dimension of a metric space $(\mathcal{X},D)$ is the smallest integer $ddim$ such that every subset $X\subseteq\mathcal{X}$ can be covered by at most $2^{ddim}$ subsets, each of diameter at most $diam_D(X)/2$. \end{defn}

We also use the notion of an $r$-net, defined next, in our work.

\begin{defn}[$r$-net] \label{defn:r-net} Let $X \subseteq \mathcal{X}$ be a point set of size $n$ in a metric space $(\mathcal{X}, D)$. An $r$-net of $X$ is a subset $N \subseteq X$ such that for any two distinct points $x, y\in N$, $D(x, y) \geq r$, and for every point $x\in X$, there exists a point $y \in N$ such that $D(x,y)\leq r$.\end{defn}

One can construct an $r$-net of a metric space in a greedy manner as follows. Initialize $N$ as an empty set. Keep on picking arbitrary points $x\in X$ such that $D(x,N) \geq r$, add $x$ to $N$, and terminate when no such points can be added.

\begin{lem}\label{lem:rnet-size} Let $(\mathcal{X}, D)$ be a metric space with doubling dimension $ddim$. For any point set $X\subseteq \mathcal{X}$ with diameter at most $M$, the size of any $r$-net $N$ of $X$ is at most $(M/r)^{O(ddim)}$. \end{lem}

Next, we describe the shortcut-reachable graph data structure proposed by  \citet{IX2023}. 

\begin{defn}[$\alpha$-shortcut-reachable graphs]\label{def:alpha-sr} A graph $G(X,E)$ is called \emph{$\alpha$-shortcut reachable} from a vertex $x \in X$ if for every point $z \in X$, either $(x,z)\in E$ or there exists a vertex $y\in X$ such that $(x,y)\in E$ and $D(x,z) \geq \alpha \cdot D(z,y)$. If $G$ is $\alpha$-shortcut reachable from every vertex $x \in X$, then the graph is called $\alpha$-shortcut reachable. \end{defn}




\subsection{Well-separated pair decomposition (WSPD)} Let $X$ be a set of $n$ points in a metric space $(\mathcal{X},D)$. A pair decomposition of $X$ is a collection $W={(A_i,B_i)}_{i=1}^s$, where $A_i,B_i\subseteq X$ are nonempty, $A_i\cap B_i=\emptyset$, and $\bigcup_{i=1}^s(A_i\times B_i)=X\times X$. We say a pair-decomposition is $1/\eps$-well-separated pair decomposition (WSPD) if $\max\{diam_D(A_i),diam_D(B_i)\}\leq \eps D(A_i,B_i)$ for every $i$, where $D(A,B)=\min_{a\in A,b\in B}D(a,b)$. WSPDs are used in spanner constructions, MST and diameter approximation, and other applications \citep{sariel-wspd,sariel-book}. We state below the WSPD results used in our work.

\begin{lem}(Size of $1/\eps$-wspd~\citep{HPM2006,HRR26})\label{lem:wspd-size-appen} For any $0<\eps\leq 1$, one can construct a $1/\eps$-wspd of size $O(n\cdot \eps^{-ddim})$ in expected time $O(2^{O(ddim)}n\log n + n \eps^{-ddim})$. \end{lem}


\begin{lem}(\citet{HRR26}) One can construct a $1/\eps$-wspd in a metric space with doubling dimension $ddim$ and aspect ratio $\Delta$ with $O(n\log (\Delta) \cdot \eps^{-ddim})$ pairs such that any point belongs to at most $O(\log (\Delta) \cdot \eps^{-ddim})$ pairs. \end{lem}


%% file: appen-related-work.tex
\section{Related Work} \label{sec:appen-related}

Clustering problems such as $k$-means and $k$-center are $\mathsf{NP}$-hard and we know constant factor approximation algorithms for these problems \citep{D2008,G1986,ANSW2019,MP2004}. \citet{MP2004} prove $\Omega(nk)$ lower bound on the running time of any constant factor randomized approximation of $k$-means. $k$-means++ is a $D^2$-sampling based algorithm for $k$-means that gives an expected $O(\log k)$-approximation. \citet{ADK2009,W2016} show how to obtain a bi-criteria $(2^{2z},O(k))$-approximation guarantee for the $(k,z)$-clustering problem. {\em Oversampling $k$-means++} uses $D^2$-sampling for $O(k)$ iterations and returns $O(1)$ factor bi-criteria approximation with constant probability for $k$-means \citep{ADK2009}.

Clustering problems have been studied in semi-supervised settings. For the cluster recovery problem, \citet{LM2022} give tight query complexity bounds with a membership-query oracle, that on a query with any two points, answers whether the points belong to the same cluster or not. To obtain a good approximate clustering solution, a number of works, including\citep{ABJK2018,MS2017}, study clustering problems assuming additional access to a noisy same-cluster query oracle. \citet{GLNS2022} study algorithms for $k$-means where noisy labels are provided for each input point using an adversarial or random perturbation of the labels. 


Several other noisy oracle models have been studied in the context of clustering \citep{BERS2020, GOR2023}. \citet{ASS2021} introduce two such query models, the adversarial quadruplet oracle and the probabilistic quadruplet oracle. The adversarial quadruplet oracle takes two pairs of points $(x_1,y_1)$ and $(x_2,y_2)$ as input, and returns an arbitrary answer if the distances between the two pairs are within a constant factor of each other. Otherwise, it correctly identifies the pair with the smaller distance. The probabilistic quadruplet oracle also takes two pairs of points as input, and with probability $p$, it identifies the pair with the smaller distance, and with probability $1-p$, it returns a wrong answer. \citet{ASS2021} study the $k$-center clustering problem using access to these noisy oracles along with access to a strong oracle, and design a constant factor approximation algorithm. Later, \citet{GRS2024} design constant-factor approximation algorithms for $k$-means and $k$-center problems in the above model, using $\Tilde{O}(k^2)$ strong oracle queries. Recently, \citet{DGLR2025} improve these results by giving constant factor approximation algorithms for both of these problems using only $\Tilde{O}(1)$ strong oracle queries. \citet{GRS2024} improve the query complexity of the $k$-center algorithm of \citet{ASS2021} and give algorithms for $k$-median and $k$-means in the above oracle models. Our weak oracle is closely related to the adversarial quadruplet oracle of \citet{ASS2021}. We give a detailed comparison of our results and the results of \citet{ASS2021} in Section \ref{lem:simulate-adv-oracle}.

\citet{BDJW2024} initiate the study of clustering problems in the weak-strong oracle model and design constant approximation algorithms for $k$-means and $k$-center problems. They also prove that any constant factor approximation algorithm for $k$-means or the $k$-center problem requires $\Omega(k^2)$ strong oracle queries in the weak-strong model. Recently, \citet{PBJ2026} have improved the bounds for $k$-clustering in the weak-strong oracle model. \citet{BDJNWZZ2025} construct a $(k,\eps)$-coreset for $k$-means in the weak-strong distance oracle model. 

\citet{XSI2024} proposed a bi-metric framework that uses two distance oracles, the {\em ground truth} and the {\em proxy} oracle. For any $x,y$, the ground truth oracle returns the exact distance $D(x,y)$, and the proxy oracle returns $d(x,y)$ such that $d(x,y) \leq D(x,y) \leq c \cdot d(x,y)$, for some $c>0$. 



%% file: appen-clustering-ddim.tex
\section{Clustering in Doubling Spaces in the Bi-metric Framework}\label{sec:appen-clustering-ddim} In this section, we design algorithms for the $k$-means and $k$-center problems assuming the strong oracle metric has doubling dimension $ddim$. The main idea here is to first construct a representative subset using only weak oracle queries, and then use strong oracle queries on the representatives to compute the final solution.

\subsection{Algorithm for $k$-means in bounded doubling dimensional metric spaces}\label{sec:appen-km-ddim} In this section, we describe a constant factor approximation algorithm for $k$-means on bounded doubling dimensional metric spaces.


\begin{thm} \label{thm:dd-km-ub} There exists a randomized algorithm that gives a constant factor approximation with constant probability for $k$-means in metric spaces with doubling dimension $ddim$, using $O((4c^2)^{2\cdot ddim_W}k^2\log^2 n)$ strong oracle queries and $O((4c^2)^{ddim_W}nk\log n)$ weak oracle queries, where $ddim_W\leq ddim \cdot \log 2c$. \end{thm}

\begin{proof} First, we run the Oversampling $k$-means++ algorithm of \citet{ADK2009} using weak oracle distances. Let $\gamma$ denote the approximation factor of the Oversampling $k$-means++ algorithm of \citet{ADK2009}, when run with the strong oracle distances. It returns a set of $t=O(k)$ centers such that the centers give $O(\gamma c^2)$ approximation with constant probability when we run the algorithm using only weak oracle distances. Let $c_1,\ldots,c_t$ be the returned centers and let $C_1,\ldots,C_t$ be their induced clusters with respect to the weak distance metric. Define $\rho_i= \sum_{x\in C_i} d(x, c_i)^2$ and $\rho= \sum_{i=1}^t \rho_i$, and let $OPT$ denote the optimal $k$-means cost using strong oracle distances. We have $\rho \le \gamma c^2 OPT$.

Now, fix a cluster $C_i$, and let $n_i=|C_i|$. If $\rho_i=0$, then we keep $c_i$ as a single center. Otherwise, set $r_i=\sqrt{\rho_i/n_i}$. Partition $C_i$ into balls $B_{i,j}=\{x\in C_i:d(x,c_i)\leq 2^jr_i\}$ and rings $R_{i,j}=\{x \in C_i : 2^j r_i < d(x,c_i) \le 2^{j+1}r_i\}$ using the weak oracle distances. The number of rings is bounded by $O(\log n_i)$ because every point $x$ in $C_i$ satisfies $d(x,c_i)\leq \sqrt{\rho_i}=\sqrt{n_i}\cdot r_i$. Using the weak oracle distances, we construct a maximal $r_i/c$-net $N_{i,0}$ of $B_{i,0}$. For each non-empty ring $R_{i,j}$, we construct a maximal $2^{j+1}r_i/c$-net $N_{i,j}$ using the weak oracle distances. Let $N_i=\bigcup_{j=0}^{O(\log n_i)} N_{i,j}$. Then, we assign every point $x \in C_i$ to its closest net point in $N_i$ using the weak oracle distances. Note that for every $x \in B_{i,0}$, we have $D(x,N_i) \leq d(x,N_i) \leq r_i/c$, and for every $x\in R_{i,j}$, we have $D(x,N_i)\leq d(x,N_i)\leq 2^{j+1} r_i/c$. Since $x \in R_{i,j}$, we have $2^{j}r_i < d(x,c_i)\leq 2^{j+1}r_i$, and hence $D(x,N_i) \leq d(x,N_i)\leq 2^{j+1}r_i/c \leq 2\cdot d(x,c_i)/c$. Summing over $B_{i,0}$ and all $R_{i,j}$, we get $\sum_{x \in C_i} d^2(x,N_i)= \sum_{x \in R_{i,o}} d^2(x,N_i)+\sum_{y \in C_i \setminus R_{i,0}}d^2(y,N_i) \leq \sum_{x \in R_{i,o}} r_i^2/c^2 +\sum_{y \in C_i} 4d^2(y,c_i)/c^2 \leq \rho_i/c^2 + 4\rho_i/c^2 =5\cdot \rho_i/c^2$. Now, summing over all the clusters, we have $\sum_{i=1}^t 5\cdot\rho_i/c^2 = 5 \cdot \rho/c^2\le 5\gamma OPT$. Using Lemma \ref{lem:rnet-size}, there can be at most $|N_{i,j}|\le (4c^2)^{ddim_W}$ net points in each ring, and since there are at most $O(\log n)$ rings and $O(k)$ clusters, the total number of net points is $|N|=\sum_{i=1}^k |N_i|=O((4c^2)^{ddim_W}k\log n)$. We note the center set $N$ gives an $O(1)$-factor bi-criteria approximation. This entire process requires $O((4c^2)^{ddim_W}nk\log n)$ weak oracle queries.

For any point $z\in N$, let $w_z$ denote the number of points assigned to it, and for $x \in X$, let $N_x$ denote the closest center of $x$ in $N$. We query the strong oracle for all pairs of points in $N$ and run the constant factor algorithm of \citet{MP2004} on the weighted $k$-means instance. Let $C$ be its returned set of at most $k$ centers. We write $\Phi(N,C)=\sum_{z\in N} w_z D(z,C)^2$, which gives a $\beta=O(1)$-approximation on this weighted instance. Then, this center set $C$ is an $O(\gamma+\beta)$-approximation for $k$-means, where $\Phi(X,C)=\sum_{x \in X} D^2(x,C)\leq O(\gamma+\beta)OPT$. Indeed, $\Phi(X,C)=\sum_{x \in X}D^2(x,C)\leq \sum_{x \in X} 2(D^2(x,N_x)+D^2(N_x,C))= \sum_{x \in X} 2D^2(x,N_x)+ \sum_{z \in N} 2w_z D^2(z,C)\leq O(\gamma+\beta)OPT$. Therefore, we obtain a $O(1)$ approximation algorithm for $k$-means with constant probability using $O((4c^2)^{2\cdot ddim_W}k^2\log^2 n)$ strong oracle queries and $O((4c^2)^{ddim_W}nk\log n)$ weak oracle queries. \end{proof}

\subsection{Algorithm for $k$-center in bounded doubling dimensional metric spaces}\label{sec:appen-kc-ddim} We design an algorithm for $k$-center problem in a (strong oracle) metric space with doubling dimension $ddim$ and state the guarantee as follows.

\begin{thm} \label{thm:dd-kc-ub} Let $0<\eps \leq 1$. There exists an algorithm that gives a $(2+\eps)$-approximation for $k$-center in metric spaces with doubling dimension $ddim$ using $O((8c^2/\eps)^{ddim_W}k^2)$ strong oracle queries and $O((8c^2/\eps)^{ddim_W}nk)$ weak oracle queries, where $ddim_W\leq ddim\cdot log 2c$. \end{thm} 
    
\begin{proof} First, we run Gonzalez's algorithm using only the weak oracle queries. Let $\{c_1,\ldots,c_k\}$ be the centers returned by the above algorithm. Let $\{C_1,\ldots,C_k\}$ be the clusters obtained by assigning each point to its nearest center in $\{c_1,\ldots,c_k\}$ using weak oracle distances. Let $\rho=\max_{x\in X} \min_{1\leq i\leq k} d(x,c_i)$, and let $OPT$ denote the optimal $k$-center cost with respect to strong oracle distances. We have $\rho\leq 2c\cdot OPT$. Set $r=\eps\rho/(2c)\leq \eps OPT$. 

For each cluster $C_i$, we construct a maximal $r$-net $N_i$ using weak oracle distances. Next, we bound $|N_i|$. Since $D(x,c_i)\leq d(x,c_i)\leq \rho$, every point of $C_i$ lies within a ball of radius $\rho$ centered at $c_i$ with respect to strong oracle distances. Moreover, any two distinct points $u,v\in N_i$ satisfy $D(u,v)\geq d(u,v)/c > r/c$. Using Lemma~\ref{lem:rnet-size}, every ball of radius $\rho$ can be covered by at most $(4c\rho/r)^{ddim_W}=(8c^2/\eps)^{ddim_W}$ balls of radius $r/(2c)$. Each covering ball contains at most one point of $N_i$, since its diameter with respect to the strong oracle is at most $r/c$. Therefore, $|N_i|\leq (8c^2/\eps)^{ddim_W}$. Let $N=\bigcup_{i=1}^k N_i$. Then, we have $|N|\leq k(8c^2/\eps)^{ddim_W}$. Furthermore, every point $x\in X$ has a representative $z\in N$ that satisfies $D(x,z)\leq d(x,z)\leq r\leq\eps OPT$. Therefore, $N$ gives a $O(1)$-factor bi-criteria approximation for $k$-center and this process requires at most $O(nk(8c^2/\eps)^{ddim_W})$ weak oracle queries.

We run Gonzalez's algorithm on $N$ using strong oracle distances, and let $C$ be the returned set of $k$ centers. The optimal clusters cover $N$ with radius at most $OPT$. The standard packing argument for Gonzalez's algorithm therefore gives $\max_{z\in N}D(z,C)\leq 2OPT$. This argument does not require the original optimal centers to belong to $N$. For every $x\in X$, choose a representative $z\in N$ with $D(x,z)\leq \eps OPT$. The triangle inequality yields $D(x,C)\leq D(x,z)+D(z,C)\leq(2+\eps)OPT$. The construction of $N$ uses only weak oracle queries. Gonzalez's algorithm on $N$ requires $O(k|N|)=O(k^2(8c^2/\eps)^{ddim_W})$ strong oracle queries, completing the proof. \end{proof}

%% file: appen-wspd.tex
\section{Missing proofs of section \ref{sec:wspd} and algorithms for $k$-center using WSPD} \label{sec:wspd-appen}

\begin{claim}\label{claim:dist-est-wspd} For every $(x,y)\in X\times X$, we have $ \widetilde{d}(x,y)\leq (1+\eps) D(x,y)$. \end{claim}

\begin{proof}
\begin{align*}
\widetilde{d}(x,y)&=d(x,a_i)+D(a_i,b_i)+d(b_i,y) && \\
                  &\leq d(x,a_i)+D(a_i,x)+D(x,y)+D(y,b_i)+d(b_i,y) && \text{(Triangle inequality)}\\
                  &\leq {diam}_d(A_i)+{diam}_D(A_i)+D(x,y)+{diam}_D(B_i)+{diam}_d(B_i) && \text{(WSPD guarantees)}\\
                  &\leq \frac{\eps}{4c}d(A_i,B_i)+\frac{\eps}{4}D(A_i,B_i)+D(x,y)+\frac{\eps}{4}D(A_i,B_i)+\frac{\eps}{4c}d(A_i,B_i) && \\
                  &\leq \frac{\eps}{4c}d(x,y)+\frac{\eps}{4}D(x,y)+D(x,y)+\frac{\eps}{4}D(x,y)+\frac{\eps}{4c}d(x,y) &&\\ 
                  &\leq \frac{\eps}{4}D(x,y)+\frac{\eps}{4}D(x,y)+D(x,y)+\frac{\eps}{4}D(x,y)+\frac{\eps}{4}D(x,y) & \\
                  &=(1+\eps) D(x,y) &&
\end{align*}

The third inequality follows from the WSPD guarantees with respect to the weak and strong metrics. Since $x\in A_i$ and $y\in B_i$, we have $d(A_i,B_i)\leq d(x,y)$ and $D(A_i,B_i)\leq D(x,y)$. The last inequality follows from the weak oracle guarantee that $d(x,y)\leq c\cdot D(x,y)$.
\end{proof}

\subsection{\texorpdfstring{Algorithm for $k$-center clustering}{Algorithm for k-center clustering}} \label{sec:wspd-k-center}

For the $k$-center problem, we implement Gonzalez's $2$-approximation algorithm in the bi-metric framework. First, we construct a $(2c/\eps)$-WSPD using weak oracle queries. We choose the first center $c_1\in X$ arbitrarily and set $C=\{c_1\}$. Using Claim~\ref{claim:wspd-km-dist}, we estimate the distances from $c_1$ to all other points. We choose the next center to maximize $\tilde{d}(x,C)$, where $\tilde{d}(x,C)=\min_{z\in C}\tilde{d}(z,x)$, and add it to $C$. We compute $\tilde{d}(x,C)$ for all $x\in X$ and choose the point for which $\tilde{d}(x,C)$ is maximized as the next center. We repeat this procedure until $k$ centers have been chosen. Since the estimated distances satisfy $D(x,C)\leq \tilde{d}(x,C)\leq (1+\eps)D(x,C)$, the standard analysis of Gonzalez's algorithm gives a $2(1+\eps)$-approximation. We require $O((2c/\eps)^{ddim_W}\log(\Delta_W))$ strong oracle queries to estimate distances from each selected center. Hence, overall, we make $O(k(2c/\eps)^{ddim_W}\log(\Delta_W))$ strong oracle queries. We state the main result below.

\begin{thm}\label{thm:wspd-kc} Given a dataset $X$ of $n$ points in a metric space with doubling dimension $ddim$ and aspect ratio $\Delta$, there exists a $2(1+\eps)$-approximation for $k$-center using $O(k(2c/\eps)^{ddim_W}\log(\Delta_W))$ strong oracle queries, where $ddim_W\leq ddim \cdot \log 2c$ and $\Delta_W\leq c\cdot \Delta$. \end{thm}

%% file: sr.tex
\section{Algorithms using shortcut-reachable graphs} In this section, we describe algorithms for {\em approximate distance estimation} and $k$-clustering problems using shortcut-reachable graph data structures in metric spaces with bounded doubling dimension and bounded aspect ratio.

\subsection{Construction of an $\alpha$-shortcut-reachable graph} We describe the construction of an $\alpha$-shortcut-reachable graph on a set of points $X$ with respect to the weak metric $d$. We fix an arbitrary point $x \in X$, and order the points of $X$ in a non-decreasing order of weak oracle distances from $x$. We choose the point $y$ with the smallest value $d(x,y)$, and add a directed edge from $x$ to $y$. Next, we consider all points $z \in X$ such that $d(x,z) \geq \alpha \cdot d(y,z)$. We assign all such points $z$ to $y$, and remove them from further consideration in this construction. We repeat this process with the remaining points. This process creates directed edges $(x,y)$ in the shortcut-reachable graph for $x$. We repeat this entire process for all points $x\in X$, and obtain an $\alpha$-shortcut-reachable graph for $X$. Next, we describe how to use this data structure for {\em approximate distance estimation} and $k$-clustering problems in metric spaces with bounded doubling dimension and bounded aspect ratio.

\citet{XSI2024} relate shortcut-reachable graphs constructed using the weak oracle to a graph constructed using the strong oracle. In the model of \citet{XSI2024}, the weak oracle underestimates distances within a factor of $c$, where as our weak oracle overestimates distances within a factor of $c$. We next show a similar guarantee that relates shortcut-reachable graphs constructed using the weak oracle to those constructed using the strong oracle. 

\begin{claim}\label{claim:alpha-weak-strong} Let graph $G$ be $\alpha$-shortcut-reachable with respect to weak oracle. Then, it is $\frac{\alpha}{c}$-shortcut-reachable with respect to the strong oracle. \end{claim}

\begin{proof} Suppose $G$ is $\alpha$-shortcut-reachable with respect to $d$, and let $x$ and $z$ be any two distinct vertices. If $(x,z)\in E$, there is nothing to do. If $(x,z)\notin E$, then using the $\alpha$-shortcut reachability criterion with $d$, there exists a vertex $y$ such that $(x,y)\in E$ and $d(x,z)\geq\alpha\cdot d(y,z)$. Using the relation between the weak oracle and strong oracle distances, we have $c\cdot D(x,z)\geq d(x,z)\geq\alpha\cdot d(y,z)\geq\alpha\cdot D(y,z)$. Dividing by $c$, we obtain $D(x,z)\geq\frac{\alpha}{c}\cdot D(y,z)$. Thus, $G$ is $\frac{\alpha}{c}$-shortcut-reachable with the strong oracle. \end{proof}

\subsection{Algorithm for approximate distance estimation}\label{sec:sr-dist} We use an $\alpha$-shortcut-reachable graph for the {\em approximate distance estimation} problem. The main idea is to construct an $\alpha$-shortcut-reachable graph using the weak oracle, and use Claim \ref{claim:alpha-weak-strong} to treat the graph as an $\alpha/c$-shortcut-reachable graph with the strong oracle. To estimate the distance between two points $x$ and $z$, we do the following. Either $(x,z)$ appears as an edge in the shortcut-reachable graph for $x$, or $z$ is considered \emph{covered} by a $y\in X$ such that $(x,y)$ is an edge in the shortcut-reachable graph and $d(x,z)\geq \alpha d(y,z)$. Let us make strong oracle queries for the edges in the graph. Then, our estimator for the distance between any $x$ and $z$ returns $D(x,z)$ is $(x,z)\in E$ and $D(x,y)+d(y,z)$ otherwise. We formalize this idea in the next claim.

\begin{thm}\label{claim:alpha-sr-dist} There exists an algorithm that gives a $(1+\eps)$-approximation of the distance between any pair of points in a metric space with doubling dimension $ddim$ and aspect ratio $\Delta$ using $O((2c/\eps)^{ddim_W} \cdot n \cdot\log(\Delta_W))$ strong oracle queries. \end{thm}

\begin{proof} We construct an $\alpha$-shortcut-reachable graph $G_{\alpha}(X,E_{\alpha})$ using the weak oracle, for $\alpha=2c/\eps$. We make strong oracle queries for edges in $E_{\alpha}$. For any pair $(x,z) \notin E_{\alpha}$, our distance estimate is $\tilde{d}(x,z)=D(x,y)+d(y,z)$, where $y$ {\em covers} $z$. Next, we prove that the {\em approximate distance estimation} guarantee holds and bound the number of strong oracle queries. 

\begin{claim}\label{claim:dist-est} If $(x,z) \notin E_{\alpha}$, then the estimate satisfies $\tilde{d}(x,z) \leq \left(1 + {2c}/{\alpha}\right) D(x,z)$. \end{claim}

\begin{proof} Using the triangle inequality and the $\alpha$-shortcut-reachable property, we have
\begin{align*}
	\tilde{d}(x,z) &\leq D(x,y) + d(y,z) \\
	&\leq D(x,y) + {d(x,z)}/{\alpha} &&\text{(by $\alpha$-shortcut reachability)} \\
	&\leq D(x,y) + {c}/{\alpha} \cdot D(x,z) &&(\text{$d(x,z)\leq c D(x,z)$}) \\
	&\leq D(x,z) + D(y,z) + {c}/{\alpha} \cdot D(x,z) &&\text{ (by triangle inequality)} \\
	&\leq D(x,z) + {c}/{\alpha} \cdot D(x,z) + {c}/{\alpha} \cdot D(x,z) &&\text{(by Claim~\ref{claim:alpha-weak-strong})} \\
	&= \left(1 + {2c}/{\alpha}\right) D(x,z).
\end{align*}
\end{proof}

\begin{claim} \label{claim:sr-neighbor-bound} For an $\alpha$-shortcut-reachable graph constructed using the weak oracle $d$, every vertex has degree at most $O(\alpha^{ddim_W} \log(\Delta_W))$, where $ddim_W\leq ddim \cdot \log 2c$ and $\Delta_W\leq c \cdot \Delta$.. \end{claim}

\begin{proof} We bound the maximum degree of a vertex in a $\alpha$-shortcut-reachable graph constructed using the weak oracle $d$. Fix a vertex $x \in X$ and consider balls centered at $x$ with radii $2^i$. There are at most $\log(\Delta_W)$ possible values for $i$, where $\Delta_W$ denotes the aspect ratio with respect to $d$. Consider a ring $R(2^{i-1},2^i)$ and take any point $y$ in this ring. Around $y$, consider a ball of radius ${2^{i-1}}/{\alpha}$, and let $z$ be any point in this ball. Then, $d(y,z) \leq {2^{i-1}}/{\alpha}$ and $d(x,y) \geq 2^{i-1}$, which implies $d(x,y) \geq \alpha \cdot d(y,z)$. Therefore, $z$ satisfies the $\alpha$-shortcut-reachable criteria with respect to $x$, and each ball contributes at most one outgoing edge from $x$. Since the weak oracle metric space has doubling dimension $ddim_W$, each ring can be covered by at most $O(\alpha^{ddim_W})$ such balls. With $\log(\Delta_W)$ rings in total, the maximum degree of any vertex is $O(\alpha^{ddim_W} \log(\Delta_W))$. \end{proof}

The number of strong oracle queries equals the number of edges, which can be expressed as the sum of degrees of the vertices. Hence, the total number of strong oracle queries is $O(n\cdot \alpha^{ddim_W} \cdot\log(\Delta_W))$. For $\alpha = {2c}/{\eps}$, a $(1+\eps)$-approximation is obtained for the distance between any two points. \end{proof}

\subsection{\texorpdfstring{Algorithm for $k$-means clustering}{Algorithm for k-means clustering}}

\begin{algorithm}[htb!]
\DontPrintSemicolon
\caption{Algorithm for $k$-means using shortcut-reachable graphs}
\label{alg:alpha-sr-km}
\SetKwInOut{Input}{Input}
\SetKwInOut{Output}{Output}
\Input{Dataset $X$, number of centers $m=O(k)$, and parameter $\eps$}
\Output{A set $C'$ of $k$ centers}

Set $\alpha=2c/\eps$.\;
Choose $c_1$ uniformly at random from $X$ and set $C=\{c_1\}$.\;
Construct $G_\alpha(c_1)$ using weak oracle distances.\;
Query the strong oracle for $D(c_1,y)$ for every neighbor $y$ of $c_1$.\;
Compute $\widetilde{d}(x,C)$ for all $x\in X$.\;
\For{$i=1$ \KwTo $m-1$}{
    Sample point $x$ as center $c_{i+1}$ with probability proportional to $\tilde{d}(x,C)^2$.\;
    Update $C\gets C\cup\{c_{i+1}\}$.\;
    Construct $G_\alpha(c_{i+1})$ using weak oracle distances.\;
    Query the strong oracle to obtain $D(c_{i+1},y)$ for every neighbor $y$ of $c_{i+1}$.\;
    Compute $\widetilde{d}(x,C)$ for all $x\in X$.\;
}
Assign each point $x\in X$ to its closest center in $C$\;
Let $C'$ be a constant factor approximation obtained by running (\cite{MP2004}) on the weighted instance constructed above.\;
\Return{$C'$}
\end{algorithm}

Algorithm~\ref{alg:alpha-sr-km} implements {\em Oversampling $k$-means++} using an $\alpha$-shortcut-reachable graph to obtain an $O(1)$-approximation with constant probability in a metric space with doubling dimension $ddim$ and aspect ratio $\Delta$. In our algorithm, after choosing a center, we use Claim~\ref{claim:dist-est} to estimate its distances to all other points within a factor of $(1+\eps)$. These distance estimates can be viewed as answers from a weak oracle with distortion factor $c'\leq (1+\eps)$. Applying Theorem~\ref{thm:appen-weak-bicriteria} with this distortion factor, we obtain that sampling $O((1+\eps)^2k)$ centers gives a $O(1)$-approximation with constant probability. For $0<\eps\leq1$, we have $(1+\eps)^2\leq 4$. We note that in each of $O(k)$ iterations, Algorithm~\ref{alg:alpha-sr-km} uses $O((2c/\eps)^{ddim_W} \log(\Delta_W))$ strong oracle queries, requiring a total of $O(k(2c/\eps)^{ddim_W}\log(\Delta_W))$ strong oracle queries.

Once we have a $(O(1),O(1))$-bi-criteria approximation for $k$-means, we can construct a weighted instance where each $x\in X$ is assigned to the closest center in $C$. Since we use $(1+\eps)$-approximate distances for this assignment process, we lose another constant factor in the construction of the weighted instance. Running any $O(1)$-factor approximation algorithm such as \cite{MP2004} on this weighted instance gives us a $O(1)$-approximation for $k$-means. We state the result for $k$-means as follows.


\begin{thm} \label{thm:k-means-sr} Given a dataset $X$ of $n$ points in a metric space with doubling dimension $ddim$ and aspect ratio $\Delta$, Algorithm~\ref{alg:alpha-sr-km} computes a $O(1)$-approximation with constant probability for $k$-means in the bi-metric framework using $O(k\cdot (2c/\eps)^{ddim_W} \cdot\log(\Delta_W)+k^2)$ strong oracle queries, where $ddim_W\leq ddim \cdot \log 2c$ and $\Delta_W\leq c\cdot \Delta$. \end{thm}


\subsection{\texorpdfstring{Algorithm for $k$-center clustering}{Algorithm for k-center clustering}}

We implement Gonzalez's algorithm for $k$-center using an $\alpha$-shortcut-reachable graph data structure in the bi-metric framework. First, we choose a point $c_1\in X$ arbitrarily and set $C=\{c_1\}$. We construct an $\alpha$-shortcut-reachable graph from $c_1$ using the weak oracle, where $\alpha=2c/\eps$. Using Claim \ref{claim:dist-est}, we obtain distances satisfying $D(c_1,x) \leq \tilde{d}(c_1,x) \leq (1+\eps) D(c_1,x)$ for every $x\in X$. Next, we choose a point that maximizes $\tilde{d}(x,C)$, where $\tilde{d}(x,C)=\min_{c\in C}\tilde{d}(c,x)$, and add it to $C$. We again construct an $\alpha$-shortcut-reachable graph from this new center and estimate its distances to all points. We repeat this process until $k$ centers have been chosen. Gonzalez's algorithm gives a $2$-approximation for $k$-center using exact distances. Using these $(1+\eps)$-approximate distances, the same analysis gives a $2(1+\eps)$-approximation for $k$-center. We construct $\alpha$-shortcut-reachable graphs from at most $k$ centers. Using Claim~\ref{claim:sr-neighbor-bound}, each selected center has at most $O((2c/\eps)^{ddim_W}\log(\Delta_W))$ neighbors. Since we make one strong oracle query per neighbor, the total number of strong oracle queries is at most $O(k(2c/\eps)^{ddim_W}\log(\Delta_W))$. We state the main result below.

\begin{thm}\label{thm:alpha-sr-kc} Given a set $X$ of $n$ points in a metric space with doubling dimension $ddim$ and aspect ratio $\Delta$, Gonzalez's algorithm can be implemented to give a $2(1+\eps)$-approximation for $k$-center using $O(k\cdot (2c/\eps)^{ddim_W} \cdot \log(\Delta_W))$ strong oracle queries, where $ddim_W\leq ddim \cdot \log 2c$ and $\Delta_W\leq c\cdot \Delta$. \end{thm}

%% file: km-lower.tex
\section{Lower bound results}

\subsection{Lower bound for approximate distance estimation}\label{sec:approx-dist}

We show a lower bound result that any algorithm for the approximate distance estimation problem requires $\Omega(n)$ strong oracle queries, even for instances in two-dimensional Euclidean spaces.

\begin{thm}\label{thm:lb-dist-est} There exists an instance in a two-dimensional Euclidean space such that any algorithm for the approximate distance estimation problem in the bi-metric framework must make $\Omega(n)$ strong oracle queries. \end{thm}

\begin{proof} We describe the construction of the hard instances as follows. The instance consists of $m = n/2$ line segments $(a_i,b_i)_{i=1}^m$. In the first instance $I_1$, we have $a_i=(i,0)$ and $b_i=(i,1)$ for all $i\in [n/2]$. Hence, we have $n/2$ unit-length line segments. The strong oracle on a query $(a,b)$, returns the exact Euclidean distance between any two points $D_{I_1}(a,b)$. 

The second instance is as follows. It also has $n/2$ line segments as above, with one of them having a different length. Let us choose one index $i^*\in [n/2]$ uniformly at random, and set $a_i^*=(i,0)$ and $b_i^*=(i,c)$, and for any $j\neq i^*$, we have $a_j=(j,0)$ and $b_j=(j,1)$. Hence, we have $D_{I_2}(a_{i^*},b_{i^*})=c$ and for any $j\neq i^*$, we have $D_{I_2}(a_j,b_j)=1$. For any query $(a_i,b_j)$ for $i\neq j$, $D_{I_2}(a_i,b_j)$ is the Euclidean distance between $a_i$ and $b_j$. 

The answers of the weak oracle are decided as follows. The weak oracle on any query $(a_i,b_i)$ on instance $I_2$, returns $d_{I_2}(a_i,b_i)=c$. For any query $(a_i,b_j)$, it returns the Euclidean distance between points $(i,0)$ and $(j,c)$. For any query $(a,b)$ on instance $I_1$, the weak oracle returns $d_{I_1}(a,b)=d_{I_2}(a,b)$. We argue that for any $(a,b)$, $d_{I_1}(a,b)\leq c\cdot D_{I_1}(a,b)$. For $a=a_i$ and $b=b_i$, $d_{I_1}(a_i,b_i)=d_{I_2}(a_i,b_i)=c\leq c\cdot D_{I_1}(a_i,b_i)$. For $a=a_i$ and $b=b_j$ with $i\neq j$, we have $d_{I_1}(a_i,b_j)=d_{I_2}(a_i,b_j)=\sqrt{(i-j)^2+c^2}\leq c \cdot \sqrt{(i-j)^2+1}=c \cdot D_{I_1}(a_i,b_j)$. Similarly, this holds for $a=a_i$ and $b=a_j$ and $a=b_i$ and $b=b_j$.

To prove the lower bound, we use Yao's minimax lemma and show that using $o(n)$ strong oracle queries, it is hard to distinguish the above instances with constant probability. Any algorithm that solves the approximate distance estimation problem must be able to distinguish these two instances; otherwise, it gives a $c$-approximation for some distances. The algorithm can distinguish the instances if it queries an edge incident on $i^*$ in $I_2$. Since the weak oracle answers for all pairs are the same in both instances, weak oracle queries do not reveal any information about $i^*$. Since the weak oracle query answers do not reveal the desired information, we must rely on strong oracle queries to gain any information about $i^*$. Hence, unless one makes $\Omega(n)$ strong oracle queries, it cannot distinguish the two instances with constant probability.

\end{proof}

\subsection{Lower Bound for $k$-center problem in general metric spaces}\label{sec:k-center-lb-gen} In this section, we show that any algorithm that gives better than a $c$-approximation for $k$-center problem in general metric spaces requires to make $\Omega(n)$ strong oracle queries. 

\begin{thm} \label{thm:general-kc-lb} Any algorithm that gives a better than $c$-approximation for $2$-center in a general metric space in the bi-metric framework must make $\Omega(n)$ strong oracle queries in the worst case. \end{thm}

\begin{proof} We use Yao's minimax principle to show the $\Omega(n)$ strong oracle query lower bound. We construct a distribution over hard instances in $\mathbb{R}^{n-1}$ under the Euclidean metric. Let one of the input points be at the origin $o$, and the other $n-1$ points be $p_1, \ldots, p_{n-1}$. We pick one point $p^\star$ uniformly at random from $\{p_1, \ldots, p_{n-1}\}$. The strong oracle distances on this instance are defined as follows: $D(o, p_i) = 1$ for all $p_i \neq p^\star$, $D(o, p^\star) = c$, $D(p_i, p_j) = \sqrt{2}$ for all distinct $p_i, p_j \neq p^\star$, and $D(p_i, p^\star) = \sqrt{1+c^2}$ for all $p_i \neq p^\star$. For the $2$-center problem on this input instance, the optimal centers are at the origin $o$ and $p^\star$, and the optimal $2$-center cost is $1$. We define the weak oracle distances as follows: $d(o, p_i) = c$ for all $i \in \{1, \ldots, n-1\}$, and $d(p_i, p_j) = \sqrt{1+c^2}$ for all distinct $i, j$. Note that $d$ is a valid metric, and just by looking at weak oracle answers, all of the points $p_1, \ldots, p_{n-1}$ look identical, and reveal no information about $p^\star$. Now, if an algorithm does not choose $p^\star$ as one of the $2$ centers, it incurs at least a $c$-approximation for $2$-center on this instance. Thus, to get a better than $c$-approximation, the algorithm must include $p^\star$ in its solution. Consider any deterministic algorithm that makes $q$ strong oracle queries. Each query involves at most $2$ points from $\{p_1, \ldots, p_{n-1}\}$, so $q$ queries involve at most $2q$ points. As long as none of these queries involves $p^\star$, all strong and weak oracle answers do not reveal any information about $p^{\star}$. Since $p^\star$ is chosen uniformly at random from $n-1$ points, the probability that $p^\star$ is included in any of these $q$ queries is at most $2q/(n - 1)$. Hence, to succeed with constant probability, the algorithm must make $q = \Omega(n)$ strong oracle queries. \end{proof}

\subsection{Lower Bound for the $k$-means in general metric spaces}\label{sec:k-means-lb-gen} In this section, we show that any algorithm achieving a better than $c$-approximation for the $k$-means problem requires $\Omega(k^2)$ strong oracle queries in general metric spaces.

\begin{thm} \label{thm:general-km-lb} Let $c > k$. Any algorithm that achieves a better than $c$-approximation for $k$-means in a general metric space in the bi-metric framework must make $\Omega(k^2)$ strong oracle queries in the worst case. \end{thm}

\begin{proof} To establish this lower bound, we adapt the hard instance of \citet{BDJW2024}. Consider the following instance in which $n-\frac{3}{2}(k-1)$ points are co-located at a single location. Of the remaining $\frac{3}{2}(k-1)$ points, we choose $k-1$ points uniformly at random and fix a uniform random matching of size $\frac{k-1}{2}$. The remaining $\frac{k-1}{2}$ points are kept isolated. The strong oracle distances on this instance are defined as follows: the pairwise distances between the co-located points are $0$, each matching edge has distance $1$, and the distance between any other pair of points is $c$. Notice that this defines a valid metric. The optimal $k$-means cost on this instance is $\frac{k-1}{2}$, achieved by placing one center at each of the isolated points, one at the co-located points, and one on each matching edge. We define the weak oracle answers on this instance as follows. We pick one matching edge uniformly at random and we set its weak oracle distance to $c$, for all other pairs, the weak oracle returns the same distance as the strong oracle. Unless we figure out the matched edge for which the weak oracle has changed its distance, any $k$-means solution incurs cost at least $\frac{(k - 3) + c^2}{2}$. This gives an approximation factor of $\Omega(c^2 / k)$, which is at least $c$ when $c > k$. Thus, unless an algorithm identifies this hidden matching edge, it incurs an approximation factor of at least $c$. Consider any deterministic algorithm that makes $q$ strong oracle queries. Since the identity of the hidden edge is distributed uniformly across $\Omega(k^2)$ pairs, the probability that these $q$ queries include this edge is $O(q / k^2)$. Hence, any algorithm must make $\Omega(k^2)$ strong oracle queries to achieve a better than $c$-approximation with constant probability. \end{proof}




%% file: relation-to-adv.tex
\section{Comparison with the Results of \citet{GRS2024} and \citet{DGLR2025}}\label{sec:quadruplet-comparison}

\citet{ASS2021} introduced two weak comparison oracles, the adversarial quadruplet oracle and the probabilistic quadruplet oracle, and studied the $k$-center problem with both oracle models. Given two pairs of points $(x_1,y_1)$ and $(x_2,y_2)$, an adversarial quadruplet oracle with parameter $\mu\geq 0$ returns Yes if $D(x_1,y_1)<D(x_2,y_2)/(1+\mu)$ and returns No if $D(x_1,y_1)>(1+\mu)D(x_2,y_2)$. If the two distances are within a factor of $1+\mu$, the oracle gives an arbitrary answer. A probabilistic quadruplet oracle with error probability $\phi<1/2$ returns Yes with probability at least $1-\phi$ when $D(x_1,y_1)\leq D(x_2,y_2)$, and returns No with probability at least $1-\phi$ when $D(x_1,y_1)>D(x_2,y_2)$. The answers of the probabilistic query oracle are independent across distinct queries and persistent when a query is repeated. Our weak oracle is closely related to the adversarial quadruplet oracle of \citet{ASS2021}. We discuss this further in Section \ref{lem:simulate-adv-oracle}. \citet{GRS2024} improve the query complexity of the $k$-center algorithm of \citet{ASS2021} and give algorithms for $k$-median and $k$-means in the above oracle models. 


\subsection{Comparison with \cite{GRS2024}, when adversarial oracle is simulated using weak oracle} \label{sec:compare-adv-weak}

We first show that for an appropriate choice of parameters $\mu$ and $c$, it is possible to simulate an adversarial quadruplet oracle query using queries to our weak oracle. Using this connection, we interpret the results of \citet{GRS2024} using the number of weak oracle queries and compare them with our results.

\begin{lem} \label{lem:simulate-adv-oracle} For $1+\mu\geq c$, it is possible to simulate an adversarial quadruplet oracle query with parameter $\mu$ using two weak oracle queries. \end{lem}

\begin{proof} Given two pairs of points $(x_1,y_1)$ and $(x_2,y_2)$, we compare $d(x_1,y_1)$ with $d(x_2,y_2)$, and return Yes if $d(x_1,y_1)<d(x_2,y_2)$. Suppose that $D(x_1,y_1)<D(x_2,y_2)/(1+\mu)$. Then, we have $d(x_1,y_1)\leq c\cdot D(x_1,y_1)<c\cdot D(x_2,y_2)/(1+\mu)\leq D(x_2,y_2)\leq d(x_2,y_2)$. Similarly, for the other direction. \end{proof}

Lemma~\ref{lem:simulate-adv-oracle} allows algorithms designed using the adversarial quadruplet oracle queries to be simulated in our bi-metric framework using weak oracle queries. Therefore, the algorithms of \citet{GRS2024} can be implemented in our bi-metric framework to give similar results with the same asymptotic query complexity. We next compare results of \citet{GRS2024} with our results using the number of strong oracle and weak oracle queries, for $c = 1+\mu$. Since the approximation factors and the query complexity bounds for \citet{GRS2024} are stared assuming that $\mu$ is a constant, we use $c=1+\mu$ to be a constant in the comparisons. We also use the doubling dimension to be a constant in these comparisons. 


\begin{itemize}
    \item $k$-center in general metric spaces: \citet{GRS2024} gives a $O(1)$-approximation for $k$-center using $O\bigl((nk+k^3)\log^2 n\bigr)$ weak oracle queries (Theorem~3.4 of \citet{GRS2024}). They first construct a coreset of size $O(k\log^2 n)$ that gives an $O(1)$-approximation, and then run a $O(1)$-approximation algorithm of \citet{ASS2021} on this coreset. In contrast, we argue that Gonzalez's algorithm can be implemented with $O(nk)$ weak oracle queries to give a $O(1)$-approximation for $k$-center.
    
    \item $k$-means in general metric spaces: \citet{GRS2024} gives a $O(1)$-approximation using $O(k^2\log^6 n)$ strong oracle queries and $O(nk\log^3 n)$ weak oracle queries. Our techniques give a $O(1)$-approximation using $O(k^2)$ strong oracle queries and $O(nk)$ weak oracle queries. We first run Algorithm~\ref{alg:k-means-appen} with $c=1+\mu=O(1)$ to obtain a $(O(1),O(1))$-bi-criteria approximation using $O(nk)$ weak oracle queries. We then assign each point to its closest center using the weak oracle and construct a weighted instance. We make strong oracle queries between all pairs of centers. Running a constant factor approximation algorithm such as \citet{MP2004} on this weighted instance gives a $O(1)$-approximation for $k$-means using $O(k^2)$ strong oracle queries and $O(nk)$ weak oracle queries.


   \item $k$-center on metric spaces with bounded doubling dimension: \citet{GRS2024} obtains a $(2+\eps)$-approximation for $k$-center using $O(k^2\log^2 n)$ strong oracle queries and $O(nk\log^3 n)$ weak oracle queries (Theorem~3.5 of \citet{GRS2024}). 
   In contrast, our Theorem~\ref{thm:dd-kc-ub} gives a $(2+\eps)$-approximation for $k$-center using $O(k^2)$ strong oracle queries and $O(nk)$ weak oracle queries.

   \item $k$-means on metric spaces with bounded doubling dimension: \citet{GRS2024} gives a $O(1)$-approximation using $O(k^2\log^8n)$ strong oracle queries and $O(nk\log^4n)$ weak oracle queries. 
   In contrast, we obtain a $O(1)$-approximation using $O(k^2\log^2 n)$ strong oracle queries and $O(nk\log n)$ weak oracle queries for $k$-means (Theorem~\ref{thm:dd-km-ub}).


\end{itemize}

\subsection{Comparison with \cite{GRS2024}, when weak oracle is simulated using adversarial oracle} \label{sec:compare-weak-adv}

We now describe a procedure to simulate our weak oracle queries using queries to the adversarial quadruplet oracle in a metric space with bounded aspect ratio. This simulation allows us to apply our techniques to obtain improved query complexity bounds for $k$-means and $k$-center problems compared with the bounds of \cite{GRS2024}. We note that this comparison holds only in metric spaces with bounded aspect ratio where as the results of \citet{GRS2024} do not require this assumption.

\begin{lem}\label{lem:simulate-weak-oracle} Suppose that we have $n$ pairs $\{(x_1,y_1),\ldots,(x_n,y_n)\}$ of points in a metric space with bounded aspect ratio. One can simulate our weak oracle with distortion factor $c=(1+\mu)^4$ using $O(\log^2 n)$ strong oracle queries and $O(n\log n)$ adversarial quadruplet oracle queries. \end{lem}

\begin{proof} We first run ADV-SORT subroutine of \cite{GRS2024} on the $n$ pairs. Using Lemma $2.1$ of \cite{GRS2024}, ADV-SORT produces a $(1+\mu)^2$-sorted sequence $\pi$ such that, for any $i>j \in[n]$, we have $D(x_{\pi(i)},y_{\pi(i)})\leq(1+\mu)^2D(x_{\pi(j)},y_{\pi(j)})$. With high probability, this subroutine uses at most $O(n\log n)$ adversarial quadruplet oracle queries.

Next, we run ADV-FILTER of \cite{GRS2024} with $\beta=2^z$ for $O(\log n)$ values of $z$, using the bounded aspect ratio assumption. Given a $(1+\mu)^2$-sorted sequence $\pi$ of $n$ pairs and a value $\beta$, ADV-FILTER returns a subset $S$ of these pairs such that, for every pair $(x_i,y_i)$, if $D(x_i,y_i)\leq \beta$, then $(x_i,y_i)\in S$, and every $(x,y)\in S$ satisfies $D(x,y)\leq (1+\mu)^4 \beta$. We begin with the smallest relevant value of $z$ and increase it by a factor of two over $O(\log n)$ rounds. These rounds form buckets in which all pairs are within a factor of $(1+\mu)^4$ of each other. Using Lemma 2.3 of \cite{GRS2024}, this step uses $O(\log n)$ strong oracle queries for each value of $z$ and $O(\log^2 n)$ strong oracle queries in total. For a pair, the simulated weak oracle finds the bucket containing it and returns $(1+\mu)^4\beta$, where $\beta$ is the value associated with that bucket. \end{proof}

Lemma~\ref{lem:simulate-weak-oracle} allows algorithms designed using weak oracle queries to be implemented in settings where one has access to adversarial quadruplet oracle queries and strong oracle queries, and also the metric space has bounded aspect ratio. We next compare our results with \citet{GRS2024} using the number of adversarial quadruplet oracle queries and the number of strong oracle queries. Since the approximation factors and the query complexity bounds for \citet{GRS2024} are stared assuming that $\mu$ is a constant, we use $c=1+\mu$ to be a constant in the comparisons. We also use the doubling dimension to be a constant in these comparisons.

\begin{itemize}
    \item $k$-center in general metric spaces: \citet{GRS2024} gives a $O(1)$-approximation for $k$-center using $O(k^2\log^2 n)$ strong oracle queries and $O(nk\log^3 n)$ adversarial quadruplet queries (Theorem~3.3 of \citet{GRS2024}). Our approach gives a $O(1)$-approximation for $k$-center using $O(k\log^2 n)$ strong oracle queries and $O(nk\log n)$ adversarial quadruplet queries. We obtain this result by adapting Gonzalez's algorithm~\cite{G1986} as follows. Suppose that at iteration $i$, we select the center $c_i$. Following Gonzalez \cite{G1986}, We need to compute distances between points in $X$ and the newly chosen center $c_i$. We apply Lemma~\ref{lem:simulate-weak-oracle} to all pairs in $X \times \{c_i\}$. This gives a weak oracle with distortion factor $O((1+\mu)^4)=O(1)$, using $O(\log^2 n)$ strong oracle queries and at most $O(|X|\log n)$ adversarial quadruplet queries. Repeating this procedure for $k$ iterations gives an $O(1)$-approximation for $k$-center using $O(k\log^2 n)$ strong oracle queries and $O(nk\log n)$ adversarial quadruplet queries. Hence, compared to \citet{GRS2024}, our approach improves on the number of strong oracle queries by a factor of $k$.

   \item $k$-means in general metric spaces: \citet{GRS2024} gives a $O(1)$-approximation using $O(k^2\log^6 n)$ strong oracle queries and $O(nk\log^3 n)$ adversarial quadruplet oracle queries. We obtain a $O(1)$-approximation using $O(k\log^2 n+k^2)$ strong oracle queries and $O(nk\log n)$ adversarial quadruplet oracle queries. We obtain this result using Algorithm~\ref{alg:k-means-appen} with the weak oracle simulated via Lemma~\ref{lem:simulate-weak-oracle}. The first center is chosen uniformly at random. Suppose that at iteration $i$, we select the center $c_i$. Note that at each iteration, we need to distances between points in $X$ and the newly chosen center $c_i$. We apply Lemma~\ref{lem:simulate-weak-oracle} to the pairs $X \times \{c_i\}$ and obtain distance estimates with a weak oracle distortion factor of $O\bigl((1+\mu)^4\bigr)=O(1)$. This step requires $O(\log^2 n)$ strong oracle queries and $O(n \log n)$ adversarial quadruplet queries. Algorithm~\ref{alg:k-means-appen} yields a $(O(1), O(1))$-bi-criteria approximation for $k$-means. Next, we assign each point to its closest center using the weak oracle distances, and construct a weighted instance. We make strong oracle queries between all pairs of centers and run a constant factor approximation algorithm such as \citet{MP2004} on the weighted instance to obtain a $O(1)$-approximation for $k$-means. This process yields a $O(1)$-approximation for $k$-means using $O(k\log^2 n + k^2)$ strong oracle queries and $O(nk\log n)$ adversarial quadruplet queries.

    \item $k$-center in bounded doubling dimensional spaces: \citet{GRS2024} gives a $(2+\eps)$-approximation for $k$-center using $O(k^2\log^2 n)$ strong oracle queries and $O(nk\log^3 n)$ adversarial quadruplet queries in metrics with doubling dimension (Theorem~3.5). With an additional bounded aspect ratio assumption, we obtain a $(2+\eps)$-approximation using $O(k\log^2 n+k^2)$ strong oracle queries and $O(nk\log n)$ adversarial quadruplet queries. We obtain this result using Lemma~\ref{lem:simulate-weak-oracle} to simulate the weak oracle queries required by the algorithm described in Section~\ref{sec:appen-kc-ddim}, with a distortion factor of $c=(1+\mu)^4=O(1)$. Since the algorithm in Section~\ref{sec:appen-kc-ddim} selects centers adaptively, it suffices to simulate the weak oracle responses between the chosen centers and all other points. With a weak oracle distortion factor of $(1+\mu)^4$, the algorithm selects a total of $O\bigl((\frac{1}{\eps})^{O(1)}k\bigr)$ centers. This process requires $O(nk\log n\bigr)$ adversarial quadruplet queries and $O(k\log^2 n\bigr)$ strong oracle queries. Once these $O(k)$ centers are obtained, we use an additional $O(k^2)$ strong oracle queries to get the final $k$ centers. This gives a $(2+\eps)$-approximation for $k$-center using $O(k\log^2 n+k^2)$ strong oracle queries and $O(nk\log n)$ adversarial quadruplet queries.

    \item $k$-means in bounded doubling dimensional spaces: \citet{GRS2024} gives a $O(1)$-approximation using $O(k^2\log^8 n)$ strong oracle queries and $O(nk\log^4 n)$ adversarial quadruplet queries. Under the additional assumption of a bounded aspect ratio, we obtain $O(1)$ approximation by using $O(k\log^3n+k^2)$ strong oracle queries and $O(nk\log^2 n)$ adversarial quadruple oracle queries. To obtain this result, we apply Lemma~\ref{lem:simulate-weak-oracle} to simulate the weak oracle queries with distortion factor $O((1+\mu)^4)=O(1)$ required by our shortcut-reachable graph based $k$-means algorithm (Algorithm~\ref{alg:alpha-sr-km}). Notice that the first step of Algorithm~\ref{alg:alpha-sr-km} adaptively constructs the shortcut-reachable graph using only weak oracle queries. To run Algorithm~\ref{alg:alpha-sr-km}, it suffices to simulate weak oracle queries between all selected centers, their direct neighbors, and all other points. Since there are $O(k\log n)$ centers and direct neighbors in total, simulating all required weak oracle queries takes $O(nk\log^2 n)$ adversarial quadruplet queries and $O(k\log^3 n)$ strong oracle queries. This yields a $(O(1),O(1))$-bi-criteria approximation, after which we make an $O(k^2)$ strong oracle queries to get the final $k$ centers. Overall, we get an $O(1)$-approximation for $k$-means using $O(k \log^3 n+k^2)$ strong oracle queries and $O(nk \log^2 n)$ adversarial quadruplet queries.

\end{itemize}

%% file: appen-exp.tex
\section{Experimental Results}\label{sec:appen-exp}

We evaluate our weak oracle bi-criteria approximation algorithm for $k$-means and our algorithms based on WSPD and shortcut-reachable graphs in the bi-metric framework for $k$-means and $k$-center on synthetic as well as real-world datasets. The bicriteria algorithm applies to general metric spaces and uses only weak oracle queries. The remaining algorithms use both weak and strong oracles, with theoretical guarantees for spaces of bounded doubling dimension and bounded aspect ratio. Their distance estimation subroutine uses either an $\alpha$-shortcut-reachable graph or a $1/\eps$-WSPD. Our experiments examine the quality of the solutions and the number of strong oracle queries required. For the weak oracle bicriteria algorithm, we vary the number of sampled centers. For the $\alpha$-shortcut reachable graph and WSPD-based algorithms, we vary $\alpha$ and $\eps$ to study the tradeoff between approximation quality and strong oracle queries.

\paragraph{Experimental setup} All experiments were conducted on a server with four Intel Xeon E$7$-$4850$ v$4$ processors running at $2.10$ GHz, with $64$ CPU cores in total. The system has $1.5$ TB of main memory and an $x86\_64$ architecture, with four NUMA nodes containing $16$ cores each.


\paragraph{Datasets} We run our algorithms on both synthetic and real-world datasets. The synthetic datasets are generated using the Gaussian mixture model (GMM). Specifically, we construct two synthetic datasets with the number of points $n$ being $20,000$ and the dimension $t \in \{10, 20\}$. To ensure the clusters are well-separated, we set the number of clusters $k$ equal to the dimension $t$. The points for the $i$-th cluster are drawn from a Gaussian distribution $\mathcal{N}(\mu^{(i)}, I)$ with an identity covariance matrix, where the mean vector $\mu^{(i)}$ is defined such that $\mu^{(i)}[i]=10^2$ and $\mu^{(i)}[j]=0$ for all $j \neq i$. This ensures that the points within the same cluster are close to each other, while the optimal clusters remain well separated.

For the real-world data, we use the MNIST dataset \citep{D2012,MH2008}. The MNIST dataset has ten clusters, so we set $k=10$. The dataset has $n=60k$ images, each with a dimension of $28 \times 28$. We apply t-SNE embeddings to embed the dataset into two dimensional subspace. It is known that MNIST with t-SNE embedding with dimension two has well separated clusters \cite{BDJW2024}, hence we use this as our original dataset.


\paragraph{Baselines in our experiments} For each dataset, we compute the complete pairwise Euclidean distance matrix in the original feature space. This matrix provides the answers for strong oracle queries. For $k$-means, our baseline is the average cost of $k$-means++ \citep{AV2007} over ten runs using these exact distances. Similarly, for $k$-center, our baseline is the average cost of Gonzalez's algorithm \citep{G1986} over ten runs using the exact distances. In the bi-criteria approximation experiments, the baseline uses $k$ centers, while our algorithm samples more than $k$ centers.

\paragraph{Construction of weak oracle} We construct weak oracle for our experiments using a Gaussian random projection of the input points. For the experiments on synthetic dataset we construct two different weak oracles. We project all two synthetic datasets into two and one dimensional subspaces, and compute the pairwise Euclidean distances in these projected spaces. These distances correspond to our weak oracle distances. For MNIST with tSNE embedding, we project  this into one dimensional subspace using gaussian random projection and compute the Euclidean distances in this subspace and these distances provide weak oracle answers for experiments on MNIST. 

\begin{remark}\label{remark:small-dist}
   We highlight that in theory, we assume weak oracle answers are at least as large as strong oracle answers, whereas in our experiments, the weak oracle answers can shrink. One simple way to meet our theoretical assumption is to scale the projected distances. Let $d_{\mathrm{proj}}(u,v)$ denote the projected distance. Since projection can decrease distances, we multiply all projected distances by a common factor $s=\max_{u,v:D(u,v)>0} D(u,v)/d_{\mathrm{proj}}(u,v)$ and define $d(u,v)=s\,d_{\mathrm{proj}}(u,v)$. This ensures that $d(u,v)\geq D(u,v)$. We compute the distortion as $c=\max_{u,v:D(u,v)>0} d(u,v)/D(u,v)$, so that $D(u,v)\leq d(u,v)\leq cD(u,v)$ for every pair. Note that since we are multiplying all distances by the same factor $s$, if we use $D^2$-sampling to select centers, this common factor gets canceled out in the numerator and denominator. Thus, running $D^2$-sampling on the raw projected distances or the scaled projected distances is essentially the same.
\end{remark}


\paragraph{Experimental results for bi-criteria Approximation for $k$-means}  We implement our bi-criteria approximation algorithm (Algorithm~\ref{alg:k-means-appen}) on GMM-based synthetic datasets and report the number of centers along with the corresponding approximation factor. The approximation factor in our experiments is computed as follows. We first use the weak oracle to select the centers. Once we have the centers, we compute the approximation factor as the ratio between the true cost of these weak-oracle centers using the strong oracle and the cost of our baseline, which samples only $k$ centers. We vary the number of sampled centers and report how the approximation factor changes. While our theoretical result shows that sampling $O(c^2k)$ centers using only the weak oracle suffices to obtain a constant-factor approximation for $k$-means, what we observe in our experiments is, one requires a substantially smaller number of centers compared to $O(c^2k)$ to get a good approximation factor.

Table~\ref{tab:n20k-sbm-k10} shows our experimental results for the GMM-based dataset with $n=20,000$ and $k=20$. The distortion factor for the weak oracle is at least $1/2786$ and at most $2.87$ in the two-dimensional projected space, and at least $1/28428232$ and at most $3.02$ in the one-dimensional projected space. The weak-oracle approximation factor for $k$-means in the one-dimensional projected space is $123.38$, whereas in the two-dimensional space it is $44.11$. Our experimental results show that by sampling slightly more centers, the performance improves significantly: $1.75k$ centers are enough to get an approximation factor of $0.9$ in the two-dimensional projected space, whereas one requires $6k$ centers to get an approximation factor of $0.69$ in the one-dimensional space.



\begin{table}[H]
    \centering
    \footnotesize
    \setlength{\tabcolsep}{6pt}
    \renewcommand{\arraystretch}{1.4}
    \begin{adjustbox}{max width=\columnwidth}
    \begin{tabular}{|l||c|c|c|c||c|c|c|c|}
        \hline
        $n=20000,k=20$
        & \multicolumn{4}{c||}{\makecell{Projected dimension two, weak oracle \\ approximation for $k$-means = $44.11$}} 
        & \multicolumn{4}{c|}{\makecell{Projected dimension one, weak oracle \\approximation for $k$-means = $123.38$}} \\
        \hline
        Number of centers
        & $1.1k$ & $1.25k $ & $1.65k$ &$1.75k$
        & $1.25k $ & $2.75k$ & $5.5k$ & $6k$ \\
        \hline
        Mean approximation factor
        & $32.13$ & $10.56$ & $5.68$ & $0.9$
        & $65.58$ & $10.33$ & $3.08$ & $0.69$\\
        \hline
        Std.\ dev.\ of approx.\ factor
        & $18.73$ & $11.75$ & $9.55$ & $0.03$
        & $21.46$ & $15.83$ & $7.17$ & $0.012$\\
        \hline
    \end{tabular}
    \end{adjustbox}
    \caption{Experimental results of Algorithm~\ref{alg:k-means-appen} on synthetic datasets with $n=20000$ and $k=20$}
    \label{tab:n20k-sbm-k20}
\end{table}

Table~\ref{tab:n20k-sbm-k10} shows the results of our weak-oracle bi-criteria approximation for $k$-means on the synthetic dataset with $n=20,000$ and $k=10$. In the two-dimensional projected space, the weak-oracle distortion factor is at least $1/2786$ and at most $2.87$, whereas in the one-dimensional projected space, it is at least $1/28428232$ and at most $3.02$. Because the distortion in the one-dimensional projected space is much larger, the resulting weak-oracle approximation factor for $k$-means is $194.55$ in one dimension, compared to $49.23$ in the two-dimensional space. Overall, our experimental results show that when the weak-oracle distortion is high, one needs to sample more centers to achieve a good approximation compared to when the distortion is low.

\begin{table}[H]
    \centering
    \footnotesize
    \setlength{\tabcolsep}{6pt}
    \renewcommand{\arraystretch}{1.4}
    \begin{adjustbox}{max width=\columnwidth}
    \begin{tabular}{|l||c|c|c|c||c|c|c|c|}
        \hline
        $n=20000,k=10$
        & \multicolumn{4}{c||}{\makecell{Projected dimension two, weak oracle \\ approximation for $k$-means = $49.23$}} 
        & \multicolumn{4}{c|}{\makecell{Projected dimension one, weak oracle \\approximation for $k$-means = $194.55$}} \\
        \hline
        Number of centers
        & $1.1k$ & $1.2k $ & $1.3k$ &$1.5k$
        & $1.5k $ & $2.3k$ & $4k$ & $4.5k$ \\
        \hline
        Mean approximation factor
        & $10.56$ & $10.62$ & $0.91$ & $0.87$
        & $106.52$ & $29.50$ & $10.16$ & $0.63$\\
        \hline
        Std.\ dev.\ of approx.\ factor
        & $28.79$ & $29.12$ & $0.05$ & $0.05$
        & $51.80$ & $43.90$ & $28.50$ & $0.034$\\
        \hline
    \end{tabular}
    \end{adjustbox}
    \caption{Experimental results of Algorithm~\ref{alg:k-means-appen} on synthetic datasets with $n=20000$ and $k=10$}
    \label{tab:n20k-sbm-k10}
\end{table}

Table~\ref{tab:mnist-km-bicriteria} reports the bicriteria approximation results for $k$-means on the $2$-dimensional t-SNE embedding of MNIST. Using a $1$-dimensional Gaussian projection of this embedding, the weak oracle achieves an approximation factor of $1.45$ for $k$-means.
\begin{table}[H]
    \centering
    \footnotesize
    \setlength{\tabcolsep}{6pt}
    \renewcommand{\arraystretch}{1.4}
    \begin{adjustbox}{max width=\columnwidth}
    \begin{tabular}{|l||c|c|c|c|}
        \hline
        MNIST with t-SNE 2D, $n=60,000$
        & \multicolumn{4}{c|}{\makecell{Projected dimension one, weak oracle  approximation \\ factor for $k$-means = $1.45$}} \\
        \hline
        Number of centers
        & $1.1k$ & $1.2k$ & $1.3k$ & $1.4k$ \\
        \hline
        Mean approximation factor
        & $1.259$ & $1.076$ & $1.012$ & $0.890$ \\
        \hline
        Std.\ dev.\ of approx.\ factor
        & $0.452$ & $0.156$ & $0.277$ & $0.149$ \\
        \hline
    \end{tabular}
    \end{adjustbox}
    \caption{Experimental results of Algorithm~\ref{alg:k-means-appen} on MNIST with projected dimension one}
    \label{tab:mnist-km-bicriteria}
\end{table}
  
\paragraph{Experimental Results for $k$-means in bi-metric framework:} We implement our algorithms for $k$-means clustering using both the $1/\eps$-wspd-based approach and the $\alpha$-shortcut-reachable graph-based approach for different values of $\alpha$ and $\eps$. For each setting, we report the approximation factor and the number of strong oracle queries used.  For the $1/\eps$-wspd-based algorithm, for a fixed value of $\eps$, we first construct the $\frac{1}{\eps}$-wspd using only the weak oracle. We then adapt $k$-means++  as follows. We pick the first center uniformly at random and count how many WSPD pairs contain this center, this determines the number of strong oracle queries needed for that center. Using these queries, we estimate the distances from this center to all other points. Next, we select the remaining centers according to the $D^2$ sampling distribution defined using these estimated distances. We repeat this process until we select $k$ centers. The total number of strong oracle queries is obtained by summing over all the strong oracle queries for selected centers, and we report this as a fraction of $nk$. To evaluate the approximation factor, we compute the $k$-means cost using the selected $k$ centers and the strong oracle distances, and compare it with the baseline $k$-means cost. We repeat this entire procedure ten times and report the average percentage of strong oracle queries and the average approximation factor across these runs. 
    
For the $\alpha$-shortcut-reachable graph-based algorithm, we follow a similar approach. Instead of constructing the full graph, we build the $\alpha$-shortcut-reachable graph only from the adaptively chosen $k$ centers. The total number of neighbors of these centers gives the total number of strong oracle queries, which we again report as a fraction of $nk$.

\begin{table}[H]
\centering
\footnotesize
\renewcommand{\arraystretch}{0.95}
\setlength{\tabcolsep}{3pt}

\begin{tabular}{|l||c|c|c||c|c|c|}
\hline
\makecell[l]{
$\text{Synthetic (Projected dimension 2)}$ \\
$\text{Weak oracle approx for $k$-means}=51.13$\\
$n=20000$ and $k=10$}
    & \multicolumn{3}{c||}{Using $\alpha$-shortcut-reachable graph}
    & \multicolumn{3}{c|}{Using $\frac{1}{\eps}$-WSPD} \\ \cline{2-7}
    & \makecell{$\alpha = 2$}
    & \makecell{$\alpha = 4$}
    & \makecell{$\alpha = 6$}
    & \makecell{$\epsilon = 1/2 $}
    & \makecell{$\epsilon = 1/4$}
    & \makecell{$\epsilon = 1/6$} \\ \hline
    \% of Strong Oracle Queries
    & $0.26$ & $0.79$ & $1.40$ & $4.33$ & $6.03$ & $7.19$ \\ \hline
    Average approx factor 
    & $4.84$ & $2.90$ & $2.93$ & $0.99$ & $0.96$ & $0.97$ \\ \hline
    Std. Dev. of Strong Oracle Queries
    &$30.9$&$101.3$&$207.2$&$694.3$&$648.58$&$822.59$ \\ \hline
    Std. Dev. of approx factor 
    &$18.86$&$13.49$&$13.57$ &$0.065$&$0.062$&$0.07$ \\ \hline
\end{tabular}

\caption{$k$-means in bi-metric framework on synthetic dataset with projected dimension two}
\label{tab:sbm-bimetric-km}
\end{table}
Table \ref{tab:sbm-bimetric-km}  and Table \ref{tab:mnist-bimetric-km} show our experimental results for our WSPD and shortcut reachable graph based algorithms for $k$-means on the synthetic dataset and MNIST, respectively.  

\begin{table}[H]
\centering
\footnotesize
\renewcommand{\arraystretch}{0.95}
\setlength{\tabcolsep}{3pt}

\begin{tabular}{|l||c|c|c||c|c|c|}
\hline
\makecell[l]{
$\text{MNIST (Projected dimension 1)}$ \\
$\text{Weak oracle approx for $k$-means}=1.45$}
    & \multicolumn{3}{c||}{Using $\alpha$-shortcut-reachable graph}
    & \multicolumn{3}{c|}{Using $\frac{1}{\eps}$-WSPD} \\ \cline{2-7}
    & \makecell{$\alpha = 250$}
    & \makecell{$\alpha = 500$}
    & \makecell{$\alpha = 1000$}
    & \makecell{$\epsilon = 0.05 $}
    & \makecell{$\epsilon = 0.03$}
    & \makecell{$\epsilon = 0.01$} \\ \hline
    \% of Strong Oracle Queries
    & $3.87$ & $6.71$ & $10.91$ & $1.13$ & $1.59$ & $3.75$ \\ \hline
    Average approx factor 
    & $1.28$ & $1.23$ & $1.20$ & $1.27$ & $1.17$ & $1.22$ \\ \hline
    Std. Dev. of Strong Oracle Queries
    &$687.2$&$854.9$&$1779.9$&$142.86$&$356.91$&$331.78$ \\ \hline
    Std. Dev. of approx factor 
    &$0.2695$&$0.2955$&$0.3313$ &$0.19$&$0.2$&$0.25$ \\ \hline
\end{tabular}

\caption{$k$-means in bi-metric framework on MNIST dataset with projected dimension one}
\label{tab:mnist-bimetric-km}
\end{table}

\paragraph{Experimental Results for $k$-center in the Bi-metric Framework.}
We run experiments for $k$-center clustering using both our $1/\eps$-WSPD algorithm and our $\alpha$-shortcut-reachable graph algorithm for different choices of $\eps$ and $\alpha$. For each setting, we report the approximation factor and the number of strong oracle queries.

For the $1/\eps$-WSPD algorithm, we fix $\eps$ and first build the $1/\eps$-WSPD using only weak oracle queries. We then adapt Gonzalez's algorithm as follows. We pick the first center uniformly at random and count how many WSPD pairs contain it; this gives the number of strong oracle queries made for that center, which we use to estimate its distance to all other points. After that, we repeatedly pick the point farthest from the centers chosen so far. Adding up the strong oracle queries over the selected $k$ centers gives the total number of strong query count, which we report as a fraction of $nk$. To compute the approximation factor, we compute the $k$-center cost of the returned $k$ centers using the exact distances and compare it with the baseline $k$-center cost. We repeat this ten times and report the average percentage of strong oracle queries and the average approximation factor.

For the $\alpha$-shortcut-reachable graph-based algorithm, we follow a similar approach. Instead of constructing the full graph, we build the $\alpha$-shortcut-reachable graph only from the adaptively chosen $k$ centers. The total number of neighbors of these centers gives the total number of strong oracle queries, which we again report as a fraction of $nk$.

\begin{table}[H]
\centering
\footnotesize
\renewcommand{\arraystretch}{0.95}
\setlength{\tabcolsep}{3pt}

\begin{tabular}{|l||c|c|c||c|c|c|}
\hline
\makecell[l]{
$\text{Synthetic (Projected dimension 2)}$ \\
$\text{Weak oracle approx for $k$-center}= 6.66$\\
$n=20000$ and $k=10$}
    & \multicolumn{3}{c||}{Using $\alpha$-shortcut-reachable graph}
    & \multicolumn{3}{c|}{Using $\frac{1}{\eps}$-WSPD} \\ \cline{2-7}
    & \makecell{$\alpha = 2$}
    & \makecell{$\alpha = 4$}
    & \makecell{$\alpha = 6$}
    & \makecell{$\epsilon = 1/2 $}
    & \makecell{$\epsilon = 1/4$}
    & \makecell{$\epsilon = 1/6$} \\ \hline
    \% of Strong Oracle Queries
    & $0.11$ & $0.36$ & $0.7$ & $2.3$ & $3.9$ & $5.2$ \\ \hline
    Average approx factor 
    & $1.07$ & $1.01$ & $0.99$ & $1.07$ & $1.03$ & $0.95$ \\ \hline
    Std. Dev. of Strong Oracle Queries
    &$12.3$&$55.2$&$121.8$&$220.23$&$706.59$&$473.57$ \\ \hline
    Std. Dev. of approx factor 
    &$0.06$&$0.16$&$0.16$ &$0.077$&$0.06$&$0.04$ \\ \hline
\end{tabular}

\caption{$k$-center in bi-metric framework on synthetic dataset with projected dimension two}
\label{tab:sbm-bimetric-kc}
\end{table}
Table \ref{tab:sbm-bimetric-kc}  and Table \ref{tab:mnist-bimetric-kc} show our experimental results for our WSPD and shortcut reachable graph based algorithms for $k$-center on the synthetic dataset and MNIST, respectively.  

\begin{table}[H]
\centering
\footnotesize
\renewcommand{\arraystretch}{0.95}
\setlength{\tabcolsep}{3pt}

\begin{tabular}{|l||c|c|c||c|c|c|}
\hline
\makecell[l]{
$\text{MNIST (Projected dimension 1)}$ \\
$\text{Weak oracle approx for $k$-center}=1.55$}
    & \multicolumn{3}{c||}{Using $\alpha$-shortcut-reachable graph}
    & \multicolumn{3}{c|}{Using $\frac{1}{\eps}$-WSPD} \\ \cline{2-7}
    & \makecell{$\alpha = 250$}
    & \makecell{$\alpha = 500$}
    & \makecell{$\alpha = 1000$}
    & \makecell{$\epsilon = 0.05 $}
    & \makecell{$\epsilon = 0.03$}
    & \makecell{$\epsilon = 0.01$} \\ \hline
    \% of Strong Oracle Queries
    & $3.42$ & $5.92$ & $9.63$ & $1.06$ & $1.56$ & $3.54$ \\ \hline
    Average approx factor 
    & $1.32$ & $1.33$ & $1.26$ & $1.31$ & $1.27$ & $1.26$ \\ \hline
    Std. Dev. of Strong Oracle Queries
    &$688.8$&$1142.2$&$2311.9$&$252.54$&$271.18$&$628.93$ \\ \hline
    Std. Dev. of approx factor 
    &$0.18$&$0.11$&$0.11$ &$0.09$&$0.099$&$0.11$ \\ \hline
\end{tabular}

\caption{$k$-center in bi-metric framework on MNIST dataset with projected dimension one}
\label{tab:mnist-bimetric-kc}
\end{table}